\PassOptionsToPackage{hidelinks}{hyperref}

\documentclass[onecolumn,letterpaper]{ibmresearch}

\usepackage{amsmath,amssymb,amsfonts,amsopn}
\usepackage{booktabs}

\usepackage{polyglossia}
\setdefaultlanguage[variant=american]{english}

\usepackage{csquotes}

\usepackage{caption}
\usepackage{graphicx}

\usepackage{subcaption}

\usepackage{multirow}
\usepackage{longtable}
\usepackage{tabularx}

\usepackage{wrapfig}

\usepackage{pdfpages}
\usepackage{xcolor}
\usepackage{siunitx}
\usepackage[toc,page]{appendix}
\usepackage{xcolor}
\usepackage[capitalise,nameinlink]{cleveref}
\crefname{figure}{Figure}{Figures}
\Crefname{figure}{Figure}{Figures}
\crefname{table}{Table}{Tables}
\Crefname{table}{Table}{Tables}
\crefname{section}{Section}{Sections}
\Crefname{section}{Section}{Sections}
\crefname{equation}{Equation}{Equations}
\Crefname{equation}{Equation}{Equations}
\usepackage{acro}

\DeclareAcronym{gpu}{
  short = GPU,
  long  = graphics processing unit
}

\DeclareAcronym{sqd}{
  short = SQD,
  long  = sample-based quantum diagonalization
}

\DeclareAcronym{sci}{
  short = SCI,
  long  = selected configuration interaction
}

\DeclareAcronym{ci}{
  short = CI,
  long  = configuration interaction
}

\DeclareAcronym{fci}{
  short = FCI,
  long  = full configuration interaction
}

\DeclareAcronym{cisd}{
  short = CISD,
  long  = configuration interaction with single and double excitations
}

\DeclareAcronym{hf}{
  short = HF,
  long  = Hartree--Fock
}

\DeclareAcronym{tpb}{
  short = TPB,
  long  = tensor-product basis
}

\DeclareAcronym{gdb}{
  short = GDB,
  long  = general determinant basis
}

\DeclareAcronym{rdm}{
  short = RDM,
  long  = reduced density matrix,
  long-plural-form = reduced density matrices
}

\DeclareAcronym{lucj}{
  short = LUCJ,
  long  = local unitary cluster Jastrow
}

\DeclareAcronym{oom}{
  short = OOM,
  long  = out of memory
}

\DeclareAcronym{hci}{
  short = HCI,
  long  = heat-bath configuration interaction
}

\DeclareAcronym{asci}{
  short = ASCI,
  long  = adaptive sampling configuration interaction
}

\DeclareAcronym{ici}{
  short = iCI,
  long  = iterative configuration interaction
}

\DeclareAcronym{soc}{
  short = SOC,
  long  = spin--orbit coupling
}

\DeclareAcronym{ghf}{
  short = GHF,
  long  = generalized Hartree--Fock
}

\DeclareAcronym{csr}{
  short = CSR,
  long  = compressed sparse row
}

\DeclareAcronym{matvec}{
  short = matvec,
  long  = matrix--vector product
}
\renewcommand{\vec}[1]{\boldsymbol{#1}}

\newcommand{\fefours}{Fe$_4$S$_4$}
\newcommand{\halfmobius}{half-Möbius}

\newcommand{\scisolversurl}{\url{https://github.com/IBM/sci-solvers}}

\newcommand{\spinsq}{\ensuremath{\langle S^2 \rangle}}

\newcommand{\subspace}{\ensuremath{\mathcal{S}}}
\newcommand{\dsub}{\ensuremath{D}}

\newcommand{\stralpha}{\ensuremath{\{\sigma_\alpha\}}}
\newcommand{\strbeta}{\ensuremath{\{\sigma_\beta\}}}
\newcommand{\nalpha}{\ensuremath{N_\alpha}}
\newcommand{\nbeta}{\ensuremath{N_\beta}}

\newcommand{\ham}{\ensuremath{H}}
\newcommand{\hcore}{\ensuremath{h_{pq}}}
\newcommand{\eri}{\ensuremath{g_{pqrs}}}

\newcommand{\norb}{\ensuremath{N_{\mathrm{orb}}}}

\newcommand{\nel}{\ensuremath{n_{\mathrm{e}}}}

\DeclareSIUnit{\hartree}{\ensuremath{E_{\mathrm{h}}}}

\newcommand{\xcReachMatch}{5}
\newcommand{\xcReachTotal}{6}
\newcommand{\xcTorchFeOurs}{\num{2.56e+08}}
\newcommand{\xcTorchFePaper}{\num{3.24e+08}}
\newcommand{\xcTorchFeNext}{\num{4.00e+08}}
\newcommand{\xcVsCells}{98}
\newcommand{\xcVsRam}{\num{0.81}--\num{0.98}}
\newcommand{\xcVsDeMilli}{\SI{7e-06}{\milli\hartree}}
\newcommand{\xcVsGpuPool}{\num{0.75}}
\newcommand{\xcVsCpuPool}{\num{0.33}}
\newcommand{\xcCoreFactor}{\num{0.44}}
\newcommand{\xcLeadFe}{\num{13}}
\newcommand{\xcLeadMoe}{\num{2.7}}

\newcommand{\xcBandT}{\SI{5.8}{\percent}}
\newcommand{\xcPairs}{30}
\newcommand{\xcRatioMedian}{\num{1.28}}
\newcommand{\xcPairsLong}{22}
\newcommand{\xcRatioLong}{\num{1.21}}

\usepackage[
  style=authoryear,
  maxcitenames=2,
  maxbibnames=10,
  backend=biber,
  ]{biblatex}

\newif\ifopenitemsfinal
\openitemsfinalfalse   % <-- flip to \openitemsfinaltrue to hide all open items

\definecolor{openitembg}{RGB}{255,242,153}
\ifopenitemsfinal
  \newcommand{\todoitem}[1]{}
  \newcommand{\todoinline}[1]{}
\else
  \newcommand{\todoitem}[1]{%
    \par\noindent
    \colorbox{openitembg}{%
      \parbox{\dimexpr\linewidth-2\fboxsep\relax}{%
        \small\textbf{[OPEN]}~#1%
      }%
    }\par\medskip%
  }
  \newcommand{\todoinline}[1]{%
    \colorbox{openitembg}{\small\textbf{[OPEN]}~#1}\linebreak[0]%
  }
\fi

\author[1]{Alex Golts\textsuperscript{$\ast$}}
\author[1]{Yoel Shoshan\textsuperscript{$\ast$}}
\author[1]{Yishai Levine}
\author[1]{May Hamri}
\author[1]{Jannis Born}
\author[1]{Patrick Ruch}
\author[1]{Vadim Ratner}
\author[1]{Moshiko Raboh}
\author[1]{Anna Van Elst}
\author[1,2]{Federico Zipoli}
\author[1]{Joris Cadow-Gossweiler}
\author[1]{Akihiro Kosugi}
\author[1]{Joris Schaller}
\author[1]{Efrat Hexter}
\author[1]{Matteo Manica}

\affiliation{1}{IBM Research}
\affiliation{2}{NCCR Catalysis, Switzerland}

\correspondingauthor{Alex Golts at alex.golts@ibm.com and Matteo Manica}{tte@zurich.ibm.com.
  \textsuperscript{$\ast$}These authors contributed equally}

\title{Eigensolvers for sample-based quantum diagonalization: a controlled benchmark}

\date{\today}

\begin{document}
\begin{abstract}
  Sample-based quantum diagonalization (SQD) and related selected
  configuration-interaction (SCI) workflows spend nearly all of their classical
  time on diagonalizing the electronic Hamiltonian projected onto a
  sampled determinant subspace. Many eigensolvers can do this, and they differ by
  orders of magnitude in cost; the literature offers little guidance on
  choosing between them. We benchmark eight backends, including the recent GPU
  implementation of selected basis diagonalization (SBD) for HPC workloads, on
  twelve molecular systems of 16 to 40 spatial orbitals, under two independent
  routes for subspace generation: measured samples from quantum circuits, and a
  synthetic expansion around the Hartree--Fock reference whose dimension we set
  directly, so that every system can be compared at the same subspace size.
  Holding the subspace fixed, wall time varies by two to four orders of magnitude. Converged ground-state energies agree to numerical noise for most backends and subspaces, and peak host memory varies by a median factor of about three. We also compare assembled and matrix-free construction of the projected Hamiltonian using the \texttt{fulqrum} library, and introduce \texttt{torch-sci}, a PyTorch-based GPU SCI solver, including its matrix-free Slater--Condon
  matvec operations, Davidson iteration, and two determinant-basis modes; it is the
  fastest backend at most subspaces on both datasets. \texttt{torch-sci}, the interface to all
  eight backends and the benchmark code are open source at \scisolversurl{}. We close with
  a selection guide from problem characteristics to solver choice.
\end{abstract}

\maketitle

\section{Introduction}\label{sec:introduction}
Quantum algorithms for molecular ground-state energies share a common division of labor. A quantum device prepares an approximate ground state and samples from it, producing a set of electronic configurations; a
classical computer then treats those configurations as a subspace and
diagonalizes the electronic Hamiltonian projected onto it.
\Ac{sqd}~\autocite{robledomoreno2025sqd} is the canonical instance, closely
related to quantum-selected configuration interaction~\autocite{kanno2023qsci}.
The same projected diagonalization underlies sample-based Krylov
diagonalization~\autocite{yu2025skqd}, demonstrated on impurity models rather than
molecules, and extensions of \ac{sqd} to excited states~\autocite{barison2025excited};
this work benchmarks the most common form of this
diagonalization, the ground state of a real molecular
Hamiltonian.
All of these methods inherit the structure of \ac{sci} methods that long predate quantum
hardware: choose a small set of determinants from a combinatorially large space,
then solve the eigenproblem exactly within that set. That template goes back to
CIPSI~\autocite{huron1973cipsi}, and underlies the modern \ac{sci}
codes: \ac{asci}~\autocite{tubman2016asci}, \ac{ici}~\autocite{liu2016ici} and \ac{hci}~\autocite{holmes2016hci,sharma2017shci}, which differ from the quantum-sampled
case only in how the determinants are chosen.

The classical half of the workflow is dominated by the projected
diagonalization~\autocite{reinholdt2025critical,sbd2026,nation2026fulqrum}, and the subspace
is far larger than the sample count suggests. All measurements here use the
\ac{tpb} convention, under which each measured bitstring is split into its
$\alpha$ and $\beta$ halves and the subspace spans the Cartesian product of the two
sets, $\dsub = \nalpha \nbeta$. Spin symmetrization pools both halves of every
bitstring into each per-spin set. This is correct for closed-shell systems,
where the Hamiltonian is invariant under $\alpha \leftrightarrow \beta$ exchange. As a result, $N$ samples give up to $2N$ strings per spin, and $\dsub$ grows in $(2N)^2$.
A few thousand bitstrings thus may span ${\sim}10^7$ determinants and fifteen
thousand may reach ${\sim}10^9$. The alternative \ac{gdb} convention reads the two
half-string arrays as parallel lists and keeps $\dsub = N$, avoiding the expansion altogether
(\cref{sec:solvers}).

An \ac{sqd} run repeats that diagonalization once per batch in every configuration-recovery iteration. The capabilities of the eigensolver therefore limit the largest subspace a workflow can afford, and hence the accuracy it can reach.

The choice of eigensolver is underexplored in the literature. A projected \ac{sci} Hamiltonian is real symmetric in the absence of \ac{soc},
extremely sparse, never assembled explicitly, and strongly
diagonally dominant, a structure that lends itself to Davidson-type
methods~\autocite{davidson1975}, Lanczos~\autocite{lehoucq1998arpack},
LOBPCG~\autocite{knyazev2001lobpcg} and specialized \ac{hci}
codes~\autocite{holmes2016hci,sharma2017shci} alike. Each makes different
assumptions about how the Hamiltonian is applied, how many eigenpairs are wanted,
whether the GPU or CPU holds the vectors, and how a spin sector is
targeted. Head-to-head comparisons of such solvers on configuration-interaction
problems come mostly from nuclear physics, whose Hamiltonians are likewise very
large and sparse: there, preconditioned block solvers proved faster than the
Lanczos solver traditionally used~\autocite{aktulga2017block,shao2018block}. In chemistry,
the determinant-based \ac{matvec} algorithms go back to \textcite{knowles1984fci} and
\textcite{olsen1988ci}, and quantum-selected expansions have been shown to be
less compact than classical \ac{sci} ones, which raises the diagonalization
cost~\autocite{reinholdt2025critical}. In a recent (30e,30o) study of diazirine photochemistry, \textcite{shivpuje2026} limited the selected subspace to $2.25\times10^{8}$ determinants to fit the classical diagonalization budget, and noted that the diagonalization cost can limit \ac{sqd} accuracy. Such budgets motivate faster eigensolvers, and benchmarks to guide their choice. The diagonalization layer itself has recently
been optimized for HPC execution: \texttt{sbd}, a GPU implementation of selected
basis diagonalization built on Thrust, scales across the nodes of a GPU
supercomputer~\autocite{sbd2026}, and \texttt{fulqrum} provides a general,
eigensolver-agnostic construction of the projected Hamiltonian in sparse or
matrix-free form for large shared-memory nodes~\autocite{nation2026fulqrum,fulqrum}.
Each of these works optimizes one layer of the workflow and reports its
performance against one or two references. None holds the subspace fixed across many
backends, separates what each keeps on the CPU and on the GPU, or reports why
each run stopped, so a user has little basis for choosing, and little sense of
what choosing wrongly costs. We include both in the comparison (\texttt{sbd} as
one of the eight backends, \texttt{fulqrum} as an alternative Hamiltonian
representation under the three library eigensolvers) and present the common
protocol and the selection guide it supports.

This paper addresses this gap in three parts.

\paragraph{A controlled cross-solver benchmark.}
We benchmark eight solver backends evaluated on both CPU and GPU and, where the solver allows it, with and without a spin-squared penalty. The benchmark covers twelve molecular systems of 16 to 40 spatial orbitals. Solvers are compared on an identical input subspace, inducing a fixed eigenproblem, so that differences in wall time and memory are attributable to the eigensolver rather than to the physics or the subspace construction. We
report the energy and the spin contamination, measured by the expectation value \spinsq{}
of the total spin squared, alongside every timing.

\paragraph{Two independent routes to the subspace.}
We benchmark on two datasets. In the first, the determinants come from measured quantum-circuit samples: for ten organic molecules from the dataset published in~\textcite{schuhmacher2026sqddata}, and separately, for two previously studied systems of 72 and 80 qubits: \fefours{} using \ac{lucj}~\autocite{robledomoreno2025sqd} and the C$_{13}$Cl$_2$ molecule, which we call the \halfmobius{} molecule after its topology, using SqDRIFT circuits~\autocite{roncevic2026halfmobius, piccinelli2026halfmobius}. We keep the samples with the correct particle number in each spin sector and build each subspace from a chosen number of distinct surviving bitstrings, so its size follows from the data. The second is synthetic: for each spin we take the \ac{hf} string and its
excitations in order of rank (singles, then doubles, and so on) until the set holds a
chosen number of strings, and pair every $\alpha$ string with every $\beta$ string.
This gives the densest product subspace of that size around the reference, with a
dimension chosen rather than inherited from the data (\cref{sec:methods}).

The two answer different questions. Sampled subspaces are the realistic input, but
their dimensions are whatever the measurements happen to give and they differ between molecules. In the constructed dataset the dimension is an
input, so the same value can be requested for every system and cost is compared at
genuinely equal work.  On both datasets, each molecule's subspace ladder is extended until a run exhausts the memory or the wall-clock budget, or until the data run out: on the quantum-sampled dataset, the valid bitstrings; on the synthetic one, the molecule's full configuration-interaction space (\cref{sec:methods}). 

\paragraph{\texttt{torch-sci}.}
One of the eight backends we benchmark is \texttt{torch-sci}, which we introduce here. It is an \ac{sci}
eigensolver written in PyTorch~\autocite{paszke2019pytorch} whose matrix-free matvec
applies Slater--Condon rules directly to determinant-index tables, so the
Hamiltonian is never assembled and the inner solve stays on the accelerator. Beyond the setup used in the benchmark, it
also supports the \ac{gdb} subspace mode and two multi-GPU modes: parallelism across solve batches, and a distributed-memory solve that splits a single subspace across GPUs to go beyond one device's memory. Supporting Information~\ref{app:torchsci}
describes its internals. It is open source as part of our \texttt{sci-solvers} package
(\scisolversurl{}), which also provides the common interface through which all eight
backends are called and the code that runs this benchmark.

Our main finding is that at an equal subspace and comparable accuracy, wall time
across solver backends spans two to four orders of magnitude. This
spread could drive solver
selection. A second result concerns whether solvers are more limited by a wall-clock budget or by memory. We report the failure mode of every configuration, so that readers can select the solver best suited to their task and resource limits.

\section{Solvers}\label{sec:solvers}
All backends solve the same mathematical problem. Given a set of
$\nalpha$ $\alpha$-strings and $\nbeta$ $\beta$-strings selected from the full
determinant space, they return the lowest eigenpair (or the lowest few) of the
electronic Hamiltonian
\begin{equation}
  \ham = \sum_{pq,\sigma} \hcore\, a^\dagger_{p\sigma} a_{q\sigma}
       + \tfrac{1}{2} \sum_{pqrs,\sigma\tau} \eri\,
         a^\dagger_{p\sigma} a^\dagger_{r\tau} a_{s\tau} a_{q\sigma}
  \label{eq:hamiltonian}
\end{equation}
projected onto the subspace $\subspace$ those strings span, where $p,q,r,s$ index
spatial orbitals, $\sigma,\tau \in \{\alpha,\beta\}$ label spin,
$a^\dagger_{p\sigma}$ and $a_{q\sigma}$ create and annihilate an electron in
spin-orbital $p\sigma$, and $\hcore$ and $\eri$ are the one- and two-body integrals
read from an FCIDUMP file. The backends differ in how
that projection is represented, how the eigenproblem is solved, and which
auxiliary quantities return with the answer.

\subsection{Shared interface}\label{sec:contract}

Every solver is reached through one common interface, provided by our open-source
\texttt{sci-solvers} package (\scisolversurl{}): a backend is selected by name,
and the call it exposes maps a batch of per-spin string pairs to the resulting
eigenstates. 

Every solve in
this paper uses the \ac{tpb} convention, in which a pair of string arrays is read as two
independent per-spin sets spanning their Cartesian product,
$\dsub = \nalpha \cdot \nbeta$. The alternative \ac{gdb}
convention reads the same two arrays as a parallel list of $N$ explicit
determinants, giving $\dsub = N$ from identical input. Five backends support this
mode (\cref{tab:solver_features}), which is not benchmarked here. Four backends also accept
complex Hermitian integrals, as arise with spin--orbit coupling or at a non-$\Gamma$
$k$-point of a periodic system, in either convention; the others accept real integrals
only. All the molecules benchmarked here have real integrals.
\Cref{tab:solver_features} summarizes the eight backends; the rest of this section
explains its columns.

\begin{table}[t]
  \centering
  \caption{Capabilities of the eight backends: the five dedicated \acs{sci} solvers,
  which build their own Hamiltonian and iteration, then the three library eigensolvers,
  generic solvers driven through a shared matvec (both families and the execution modes
  are described in \cref{sec:families}). Execution modes: GPU (vectors and products on the device), hybrid (matvec on
  the GPU, iteration on the host) and CPU. ``operator penalty'' denotes a spin
  penalty added to the operator inside the solve, ``filter'' post-hoc spin
  selection by oversolving. \texttt{dice} and \texttt{sbd} return per-orbital
  occupancies rather than \acs{rdm}s. 
  ``multi-root" means whether the backend supports solving for excited states. ``\acs{gdb}" means whether the backend supports the explicit determinant-list
  subspace contract of \cref{sec:solvers}. ``complex'' means whether the backend supports complex
  Hermitian integrals.}
  \label{tab:solver_features}
  \small
  \begin{tabularx}{\textwidth}{lccccccX}
    \toprule
    backend & execution modes & multi-root & spin & \acs{rdm}s & \acs{gdb} & complex & configs benchmarked \\
    \midrule
    \texttt{torch-sci}      & GPU/CPU & yes & operator penalty & 1\&2 & yes & yes & GPU/CPU $\times$ pen.\ on/off \\
    \texttt{pyscf} & CPU     & yes & operator penalty & 1\&2 & no & no & pen.\ on/off \\
    \texttt{pyscf\_davidson}& CPU     & yes & operator penalty & 1\&2 & no  & no & 1 \\
    \texttt{sbd} & GPU/CPU & no  & none           & no & yes & no & GPU/CPU \\
    \texttt{dice} & CPU     & yes & none           & no & no & no & 1 \\
    \midrule
    \texttt{arpack} & hybrid/CPU & yes & filter         & 1\&2 & yes & yes & 1 (hybrid) \\
    \texttt{lobpcg} & hybrid/CPU & yes & filter         & 1\&2 & yes & yes & 1 (hybrid) \\
    \texttt{primme} & hybrid/CPU & yes & filter         & 1\&2 & yes & yes & 1 (hybrid) \\
    \bottomrule
  \end{tabularx}
\end{table}

\subsection{Algorithmic properties}

\paragraph{Matrix-free operation.}\label{sec:matfree}
A subspace of $10^9$ determinants corresponds to a $10^9 \times 10^9$ matrix, which can be infeasible to store even when exploiting sparsity. Iterative eigensolvers do not need it: they need
its \emph{action}, the product $\ham \vec{v}$ for vectors they choose. All backends
except \texttt{dice}~\autocite{holmes2016hci,sharma2017shci}, which stores a sparse $\ham$ by default, compute that product on
demand and leave $\ham$ implicit, never building the matrix. The cost is therefore set
by how expensive each product is and by how many products the solver needs in total to
converge, that is, the number of iterations times the number of products per iteration.
The alternative is to assemble a sparse $\ham$ once per solve and reuse it in every
product.
\Cref{sec:res_fulqrum} measures this trade-off with
\texttt{fulqrum}~\autocite{nation2026fulqrum,fulqrum}, a C++/OpenMP library for quantum
subspace diagonalization, run here on CPU in place of the PyTorch matvec those solvers
otherwise use there, under
\texttt{arpack}~\autocite{lehoucq1998arpack}, \texttt{lobpcg}~\autocite{knyazev2001lobpcg}
and \texttt{primme}~\autocite{stathopoulos2010primme}, in three modes. In \ac{csr} mode
\texttt{fulqrum} assembles the projected Hamiltonian once per solve in \ac{csr} format,
and every product is then a sparse \ac{matvec}; to allocate the matrix only once, at its
exact size, it traverses the subspace twice, first counting the non-zeros of each row
and then computing them. Fast \ac{csr} mode computes the elements in a single
traversal, appending each row's nonzeros to a growable buffer, and then copies the buffers into
the \ac{csr} matrix, which is faster but holds roughly twice the memory while building.
In matrix-free mode \texttt{fulqrum} stores no matrix: each product loops over the
subspace, finds each determinant's coupled determinants by bit flips and a hash-table
lookup, and evaluates their matrix elements from the operator's terms, so, like the
batched kernel, it regenerates $\ham$ in every product.

\paragraph{Davidson method and preconditioning.}
Five backends (\texttt{pyscf}~\autocite{sun2020pyscf}, \texttt{pyscf\_davidson}, \texttt{torch-sci},
\texttt{sbd}~\autocite{sbd2026} and \texttt{dice}) use Davidson's method~\autocite{davidson1975}, which
builds a small subspace of trial vectors and expands it along the preconditioned
residual $M\vec{r}$. Here $\vec{r} = (\ham-\lambda I)\vec{v}$ is the residual of the current
approximate eigenvector $\vec{v}$, $\lambda$ is the current estimate of the eigenvalue
(the Rayleigh quotient of $\vec{v}$) and $I$ is the identity matrix. A good preconditioner $M$ is an inexpensive approximation to
$(\ham-\lambda I)^{-1}$; here $M = (\mathrm{diag}\,\ham - \lambda I)^{-1}$, which is cheap
to apply and accurate because an \ac{sci} Hamiltonian is strongly diagonally dominant. The other
three are general-purpose library eigensolvers: they are not specific to
configuration interaction and access $\ham$ only as a black-box linear operator
through a \ac{matvec} callback (\cref{sec:families}). \texttt{arpack} is an implicitly restarted
Lanczos method, run without a preconditioner;
\texttt{lobpcg} is a locally optimal block preconditioned conjugate-gradient
method; and \texttt{primme},
at its default setting, switches dynamically between a generalized Davidson
(GD+$k$)~\autocite{stathopoulos1998restarting,stathopoulos2007nearly} and a
Jacobi--Davidson (JDQMR)~\autocite{stathopoulos2007nearly} method. \texttt{lobpcg} and \texttt{primme}
are given the same diagonal preconditioner, with a fixed shift below the smallest
diagonal element. Differences among the Davidson codes therefore come mainly from
the cost per product, the device and the implementation; differences from \texttt{arpack} also reflect its lack of a preconditioner.

\subsection{Solver families and execution modes}\label{sec:families}

\paragraph{Dedicated \acs{sci} solvers.} \texttt{pyscf},
\texttt{pyscf\_davidson}, \texttt{torch-sci}, \texttt{sbd} and
\texttt{dice} each build their own representation of the Hamiltonian and run their own iteration, returning chemistry-aware
quantities with the result: occupancies, \acp{rdm}, and \spinsq{}.
\texttt{pyscf\_davidson} calls the same PySCF Davidson solver as \texttt{pyscf}, with the
same settings, but directly, so it times the PySCF kernel without the qiskit-addon-sqd~\autocite{qiskit_addon_sqd}
interface that \texttt{pyscf} goes through, as it would in an \ac{sqd} pipeline. That interface builds the one- and two-particle
\acp{rdm} after every solve, inside the timed call; \texttt{pyscf\_davidson} builds only
the one-particle \ac{rdm}, which shortens the solve by a median of about \SI{20}{\percent} at identical
energies, on both datasets (\cref{sec:res_equal}).
Like \texttt{pyscf}, it works in the full subspace rather than the packed half-size spin
sector the library eigensolvers use.
\texttt{torch-sci}, the backend introduced in this work, is written in
PyTorch~\autocite{paszke2019pytorch} and never assembles the Hamiltonian, not even
sparsely: each matvec regenerates the coupled determinants from Slater--Condon rules
and applies the integrals directly, so memory scales with the wavefunction rather
than the number of non-zeros. It keeps the whole Davidson iteration on the GPU;
Supporting Information~\ref{app:torchsci} describes its implementation and the
features not benchmarked here.

\paragraph{Library eigensolvers.} \texttt{arpack},
\texttt{lobpcg} and
\texttt{primme} are generic eigensolvers that know
nothing about electronic structure. A shared layer reduces the sampled subspace to
a linear operator, with the same spin symmetrization for all three, and each solver
drives it through one matvec callback. On GPU that matvec is the same Triton~\autocite{tillet2019triton} kernel
\texttt{torch-sci} uses, so the comparison between them isolates where the iteration
runs; Supporting Information~\ref{app:kernel} compares it with the general batched
PyTorch kernel, and with the same solvers run entirely on CPU.

\paragraph{Execution modes.} We characterize the solvers by the execution modes they support. In \emph{GPU} mode
the vectors and every product stay on the device: \texttt{torch-sci} runs its whole
iteration there, and \texttt{sbd} moves only the small projected matrix to the host
to diagonalize it. In \emph{hybrid} mode, applicable to \texttt{arpack}, \texttt{lobpcg} and
\texttt{primme}, the matvec runs on the GPU but the iteration
(orthogonalization, the Rayleigh--Ritz projection, restarts and convergence tests)
runs on the host in the SciPy~\autocite{virtanen2020scipy} or PRIMME driver, so every product copies the vector
to the device and the result back. In \emph{CPU} mode everything stays on the host.

\subsection{Practical differences}

Beyond the algorithm, the backends differ in how they handle spin, when they declare
convergence and what they require to install.

\paragraph{Spin handling.}
\texttt{pyscf}, \texttt{pyscf\_davidson} and \texttt{torch-sci} support a
spin-penalty constraint at the operator level. The library eigensolvers allow a
post-hoc filter that oversolves and discards roots whose
\spinsq{} misses the target. \texttt{sbd} has no mechanism and rejects a spin
target rather than returning the wrong sector. \texttt{dice} has none either:
its \texttt{spin} keyword only sets the spin projection of the starting determinant,
not the total spin of the solution. In
this benchmark we run \texttt{pyscf} and \texttt{torch-sci} both with and without the
penalty, and all other backends, including \texttt{pyscf\_davidson}, without a spin
target. The post-hoc filter of \texttt{arpack}, \texttt{lobpcg} and
\texttt{primme} is therefore implemented but not exercised here. Throughout the benchmark we solve only for the ground state.

\paragraph{Convergence criteria and iteration budgets.}
All solvers iterate until the residual of the Ritz pair $(\lambda, v)$,
\begin{equation}
      r = \lVert H v - \lambda v \rVert ,
\end{equation}
falls below a threshold, or until an iteration budget runs out, but they differ in how that threshold is scaled by the user-supplied tolerance $\tau$. Since the same nominal $\tau$ means different things in different solvers, we distinguish three conventions. Where backends expose the same parameters, we matched them; where the parameters mean something different, we converted them; and where a backend cannot be configured like the others, we kept the library defaults.

\emph{(i) Absolute residual.} \texttt{torch-sci}, \texttt{sbd}, \texttt{lobpcg} and \texttt{dice} stop when
\begin{equation}
      r < \tau .
\end{equation}
We use $\tau = 10^{-4}$ for all but \texttt{dice}. \texttt{pyscf} and \texttt{pyscf\_davidson} take their tolerance as $\tau^2$, applied to the residual through $\sqrt{\cdot}$ and directly to the energy change, so we pass $10^{-8}$, which gives the same residual bound $r < 10^{-4}$ plus a test on the energy change. The Davidson backends (\texttt{torch-sci}, \texttt{sbd}, \texttt{pyscf}, \texttt{pyscf\_davidson}) share a budget of 80 matvecs with a subspace of 10 vectors, and \texttt{lobpcg} runs at most 80 iterations.
\texttt{dice} runs a loose Davidson solve followed by a final tight one, both stopping on the residual. Its subspace size and iteration cap (800 per root) are fixed in its code, so its iteration cannot be matched to the others; we kept its default tolerances, $5\times10^{-5}$ for the loose solve and $10^{-5}$ for the final one.

\emph{(ii) Relative to the eigenvalue.} ARPACK scales the threshold by the magnitude of the eigenvalue being converged:
\begin{equation}
      r \le \tau \cdot |\lambda| .
\end{equation}
We set $\tau = 4\times10^{-7}$, which at the electronic energies here, of order \SI{e2}{\hartree}, corresponds to $r \approx 10^{-4}$, and a Krylov dimension of 21, so that four restarts amount to the same 80 matvecs.

\emph{(iii) Relative to the spectral radius.} By default PRIMME scales the threshold by an estimate of the largest-magnitude eigenvalue of the operator, made during the run:
\begin{equation}
      r < \tau \cdot \lVert H \rVert_2 .
\end{equation}
At the energies here that would make $\tau = 10^{-4}$ correspond to $r \approx 10^{-2}$. PRIMME also accepts the norm as an input; we set it to $1$, which turns the test into $r < \tau$, the same absolute residual bound as for the Davidson backends, with up to \num{5000} restarts.

\paragraph{Installation cost.}
This is a real constraint that a timing table hides
(\cref{tab:install}). Six backends are ordinary Python packages;
\texttt{sbd} and \texttt{dice} need a compiled toolchain. \texttt{torch-sci}'s
GPU support comes through PyTorch
and needs no compiler, no vendor SDK and no
external binary.

\begin{table}[t]
  \centering
  \caption{Installation requirements beyond \texttt{pip}/\texttt{uv}.}
  \label{tab:install}
  \small
  \begin{tabularx}{\textwidth}{>{\raggedright\arraybackslash}p{0.35\textwidth}>{\raggedright\arraybackslash}p{0.2\textwidth}X}
    \toprule
    backend & GPU compiler toolkit & non-Python build \\
    \midrule
    \texttt{torch-sci}, \texttt{pyscf}, \texttt{pyscf\_davidson},
    \texttt{arpack}, \texttt{lobpcg}, \texttt{primme} & no & none \\
    \texttt{sbd}  & NVIDIA HPC SDK & \texttt{pybind11} extension compiled at install against local MPI and BLAS \\
    \texttt{dice} & no & separate \texttt{Dice} C++ executable (MPI, Boost, HDF5) \\
    \bottomrule
  \end{tabularx}
\end{table}

\section{Benchmark design}\label{sec:methods}
\subsection{Benchmark protocol}

Throughout the benchmark, every backend receives an identical subspace and identical
Hamiltonian integrals, read from the same FCIDUMP files. This is what makes cross-solver timing comparisons meaningful for any given molecular system and subspace size. Loading the measurement data, fixing the seed, subsampling to a target
count and converting bitstrings to the pair of per-spin half-string sets $(\stralpha, \strbeta)$ that the solvers receive all happen upstream of
the solver call, and only the diagonalization is timed. The benchmark code, including the
scripts that build the quantum-sampled and synthetic inputs, is in the \texttt{benchmark} directory of the
\texttt{sci-solvers} repository (\scisolversurl{}).

\paragraph{Differences between backends.} The subspace and integrals are shared; how
each backend uses them internally is not. These differences affect how the measured results should be interpreted: 
\begin{itemize}
    \item the spin request: the
unpenalized configurations return the lowest eigenpair of
any spin, while the penalized ones return the lowest singlet
(\cref{sec:solvers}).
\item the size of the matrix: \texttt{arpack},
\texttt{lobpcg} and \texttt{primme} work in a packed basis for the part of the
spin-symmetrized subspace that is symmetric under $\alpha \leftrightarrow \beta$
exchange, about half its dimension, while the other backends iterate on
full-length vectors (\cref{sec:families}).
\item in GPU mode \texttt{torch-sci} and \texttt{sbd} keep
vectors and products on the device, while in hybrid mode \texttt{arpack},
\texttt{lobpcg} and \texttt{primme} use it for the matvec only
(\cref{sec:families}).
\end{itemize}

The second and third are design choices that come
with the backend. They are part of what a user chooses between, and a comparison of backends with different designs can help in that choice. The first implies a different input task, but every
penalized configuration has an unpenalized twin, and twins
differ in time far less than backends differ from one another
(\cref{sec:res_equal}). The comparison across all eight backends therefore stands;
the twins isolate the part of it attributable to spin.

Each measurement is the mean over three timed invocations preceded by an untimed
warm-up. We record wall time, total and electronic energy, \spinsq{}, a per-run convergence flag, peak host RAM, peak GPU memory, the subspace dimension and $\alpha/\beta$ determinant
counts. Provenance (host, CPU and GPU model, available cores and RAM) and SHA-256
hashes of the FCIDUMP and samples files accompany every result.

Energies and \spinsq{} are reported for every configuration and never used to
filter results. This keeps visible any
solver whose speed or reach comes at the expense of convergence.

\subsection{Molecules}

Twelve diverse molecular systems spanning 16 to 40 spatial orbitals were selected for the benchmark: the iron--sulfur cluster \fefours{}~\autocite{robledomoreno2025sqd}, the \halfmobius{} molecule (C$_{13}$Cl$_2$)~\autocite{roncevic2026halfmobius,piccinelli2026halfmobius}, and ten small organic molecules, labelled \texttt{mol\_}$k$ by their ID in~\autocite{schuhmacher2026sqddata}. \Cref{tab:identities,tab:molecules} in Supporting Information~\ref{app:molecules} give their chemical identities and sizes.

\subsection{Two routes to the subspace}

In both datasets each spin has a set of distinct half-strings, and the subspace is
their Cartesian product, $\dsub = \nalpha\nbeta$. The twelve systems are
closed-shell, so one set serves both spins and $\dsub = \nalpha^2$: on the
quantum-sampled dataset by pooling the $\alpha$ and $\beta$ halves of every bitstring
(spin symmetrization), on the synthetic one by construction. Because a determinant
pairs one half-string of each spin, differences in reach look larger in determinants
than in half-strings: ten times as many half-strings per spin give a hundred times as
many determinants.

\paragraph{The quantum-sampled dataset.} Determinants come from bitstrings
measured on quantum hardware: an \ac{lucj}~\autocite{motta2023lucj} circuit for
\fefours{}, an iron--sulfur cluster with 36 orbitals, and a randomized
sample-based diagonalization protocol (SqDRIFT)~\autocite{piccinelli2025sqdrift}
for the other eleven, including the \halfmobius{} molecule, with 40 orbitals.
The Hamiltonians and hardware samples of the ten organic molecules, measured on the
IBM Heron r3 processor \texttt{ibm\_aachen}, are published in an open
dataset~\autocite{schuhmacher2026sqddata}. A SqDRIFT circuit may measure its qubits in a randomized order: the randomization is applied whenever the mode-rebalancing step that reduces circuit depth succeeds, and the dataset records the resulting permutation per circuit. As its documentation specifies, we reorder each circuit's bitstrings by that permutation, taking a circuit without one as unpermuted, before pooling them. We then keep only the samples whose bitstring holds the expected number of electrons in each spin sector ($N_\alpha$ in the $\alpha$ half and $N_\beta$ in the $\beta$ half). This leaves between \num{1800} and \num{76000} distinct bitstrings, depending on the molecule. With this pooling, $N$ bitstrings yield up to $2N$ distinct half-strings per spin, or fewer where halves recur. From the filtered set, we draw up to \num{15000} distinct bitstrings per subspace. This results in subspaces spanning $4.4\times10^{6}$ to $9.0\times10^{8}$ determinants in product space. 
This variation reflects both the different numbers of valid samples per molecule and the different
numbers of unique α and β half-strings, since duplicates reduce the subspace size.

\paragraph{The synthetic dataset: a subspace of chosen dimension.} The second dataset contains no quantum data. Its determinants are generated from the \ac{hf} reference by successive excitations, which lets the subspace dimension be set exactly. This is complementary to the quantum-sampled dataset, in which the dimension is determined by the measurement outcomes and therefore differs between molecules.

Getting that control requires budgeting the excitations by the right quantity. Generating a given number of determinants by excitation from the \ac{hf} reference yields fewer distinct strings of each spin than determinants, because the excitations share strings: every $\beta$-only excitation keeps the \ac{hf} $\alpha$ string, and every $\alpha$-only excitation keeps the \ac{hf} $\beta$ string. The product subspace is therefore smaller than the square of the number of determinants generated.
Instead, we budget the half-strings: for a target $\nalpha$, we grow $\alpha$-only excitations until the
pool holds $\nalpha$ distinct half-strings and use the same set for $\beta$, so that
$\dsub = \nalpha^2$ exactly.

The required excitation rank is not fixed; it depends on the target size and the molecule: the
$\alpha$ pool reachable within rank $r$ is
$\sum_{k \le r} \binom{\nel}{k}\binom{\norb - \nel}{k}$, where $\nel$ is the number of electrons per spin,
so we take the smallest $r$ whose pool suffices. For example, at $\dsub = 1.6\times10^{7}$ it is $r=2$ for \fefours{} and
$r=5$ for \texttt{mol\_670}.

Two points are worth noting:
\begin{itemize}
\item The subspace is \textbf{not} \ac{cisd}. A product of two rank-$r$ pools contains an $\alpha$ double paired with a $\beta$
double, which is a quadruple overall. What holds exactly is $\alpha$ rank
$\le r$, $\beta$ rank $\le r$, total rank $\le 2r$, with shells complete up to the
highest rank not truncated. Hence a \ac{tpb} subspace cannot equal a total-rank
truncation such as \ac{cisd}: containing all $\alpha$-only and all $\beta$-only
excitations up to some rank also brings in their products, up to twice that rank.

\item The reachable dimension is
bounded by the molecule, not by the budget: the $\alpha$ pool saturates at
$\binom{\norb}{\nel}$, so the largest product subspace a system
admits is its \ac{fci} dimension. For the smaller molecules, this limit lies below the $\nalpha=\num{18000}$ cutoff we use as the maximum. For example, for \texttt{mol\_670} the \ac{fci} limit is $1.9\times10^{7}$, so around $\nalpha=\num{4350}$. 
\end{itemize}

\subsection{Subspace size variation}

For each molecule and solver backend configuration we evaluate a ladder of subspace sizes, stopping at the first size that fails. The largest size that
succeeded is that configuration's \emph{reach}. 

In the quantum-sampled dataset we vary the number of distinct bitstrings drawn, $N$, between 100 and \num{15000}, or up to the number available for each molecule. The subspace dimension it
produces in TPB follows from the data. Per molecule, every backend receives the same subspace at a given
count.

In the synthetic dataset we vary $\nalpha$ between 100 and \num{18000}, resulting in $\dsub = \nalpha^2$ running from $10^{4}$ to $3.2\times10^{8}$, or up to the last step before the \ac{fci} dimension of each molecule.

For every subspace reach result we also record why it stopped: GPU memory, host memory, the wall-clock budget, non-convergence or a software limit. These reasons say different things about a solver: one that appears not to scale may simply be slow. \Cref{fig:reach,fig:reach_hf} show the reason for each.

\subsection{Hardware and budgets}

All measurements run in containers on one cluster of Intel Xeon (Cascade Lake)
hosts with NVIDIA A100-SXM4 (\SI{80}{\giga\byte}) GPUs. A GPU configuration runs in a
pod with one GPU, 8 cores and \SI{100}{\gibi\byte} of host memory; a CPU configuration
runs in a pod with 16 cores and \SI{200}{\gibi\byte}. Three budgets apply: the pod's
host-memory limit, enforced as a cgroup cap, and two wall-clock caps: \SI{6}{\hour} on each timed
solve, enforced in the process, and \SI{24}{\hour} on everything run at one subspace size (set-up,
warm-up and the three timed solves). The size cap was not enforced on every scan; where it
was not, a run can only stop on the \SI{6}{\hour} cap.
GPU configurations use one device; no
multi-GPU or multi-node measurement is reported. As a robustness check, a part of the quantum-sampled benchmark was
also repeated on a second cluster (Supporting Information~\ref{app:second_cluster}).

\section{Results}\label{sec:results}
We organize the findings around three questions: (i) At a fixed subspace, what does
the choice of backend cost in wall time and memory (\cref{sec:res_equal})? (ii) What is
the maximal subspace size each backend can reach, and what limits it
(\cref{sec:res_reach})? (iii) Do the backends return the same answer, in energy and in
spin, so that their speed and reach can be compared fairly (\cref{sec:res_quality})?
We then report peak memory (\cref{sec:res_memory}) and what assembling the Hamiltonian,
instead of applying it matrix-free, would change (\cref{sec:res_fulqrum}).

\subsection{Cost at a fixed subspace}\label{sec:res_equal}

\begin{figure}[t]
  \centering
  \includegraphics[width=\textwidth]{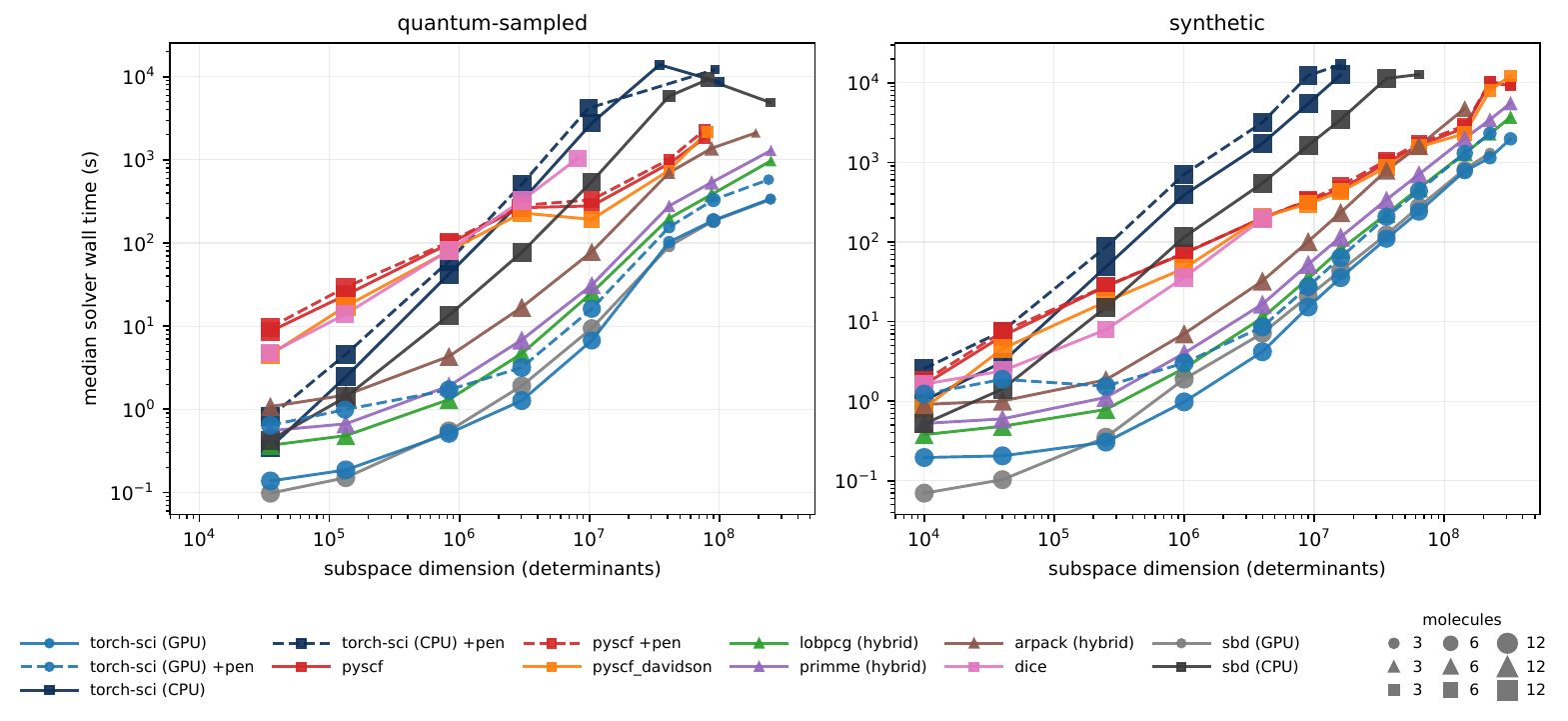}
  \caption{Median solver wall time over molecules against subspace dimension,
  quantum-sampled (left) and synthetic (right) datasets. Solid lines are
  unpenalized configurations, dashed lines their spin-penalty twins; circles mark
  GPU, triangles hybrid and squares CPU configurations (\cref{sec:families}). Quantum-sampled dimensions differ per molecule and are
  grouped into half-decade bins, each marker at the median dimension of its bin;
  synthetic dimensions are shared by all molecules. Marker area is proportional to
  the number of molecules in each point, and the key shows reference sizes; points
  pooling fewer than three molecules are not shown.}
  \label{fig:time_agg}
\end{figure}

\begin{figure}[p]
  \centering
  \includegraphics[width=\textwidth]{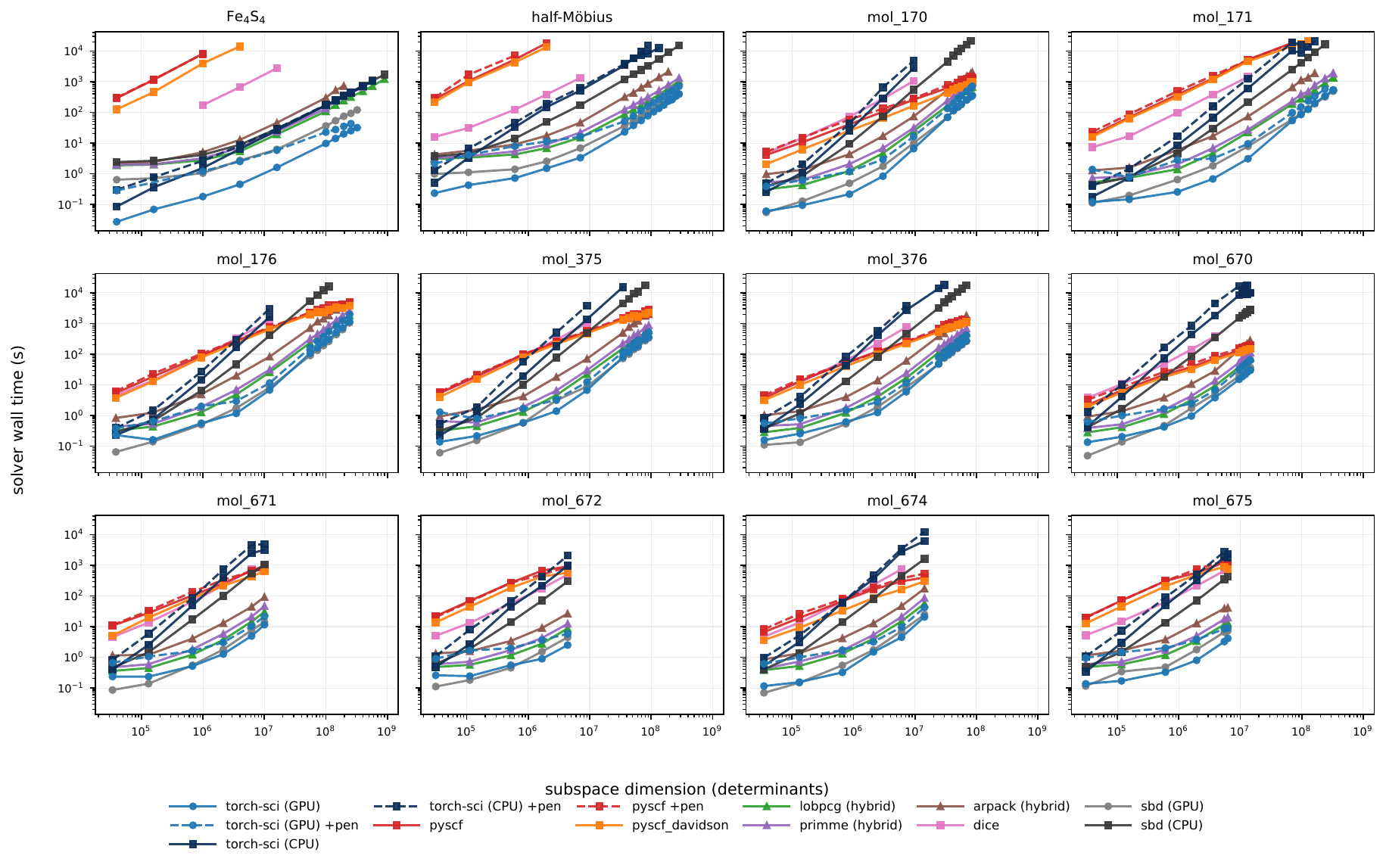}
  \caption{Solver wall time against subspace dimension, quantum-sampled dataset, per
  molecule. Solid lines are unpenalized configurations, dashed lines their
  spin-penalty twins; circles mark GPU, triangles hybrid and squares CPU configurations. Both axes are
  logarithmic, and all panels share the same axis limits. Curves end where that configuration's run stopped; see
  \cref{fig:reach} for why each one stopped.}
  \label{fig:time_vs_dim}
\end{figure}

\begin{figure}[p]
  \centering
  \includegraphics[width=\textwidth]{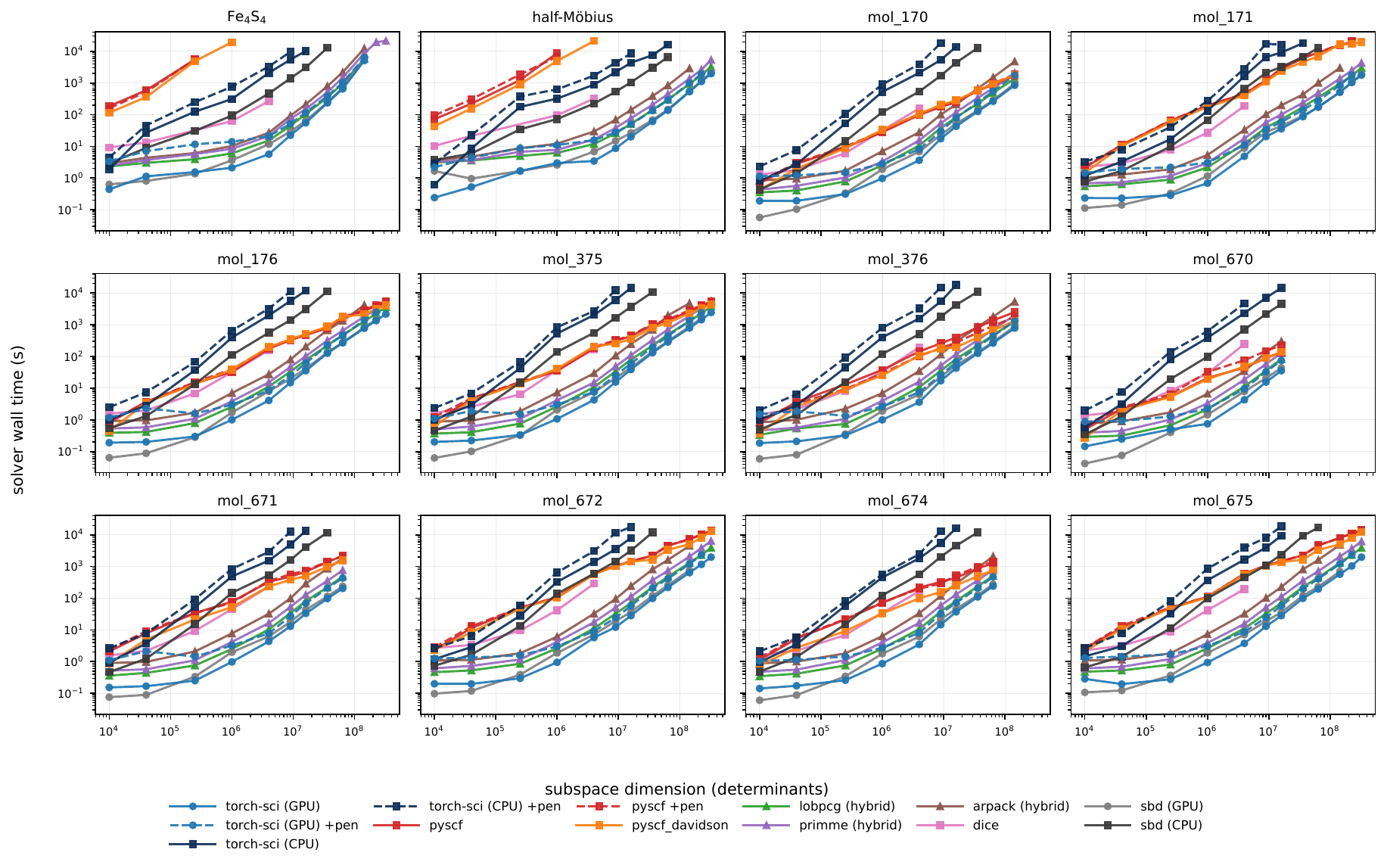}
  \caption{Solver wall time against subspace dimension, synthetic dataset, per
  molecule. Conventions as in \cref{fig:time_vs_dim}. Because the dimension is an
  input here, the same subspace dimensions recur on every molecule, so the curves are directly
  comparable across panels in a way the quantum-sampled ones are not.}
  \label{fig:time_vs_dim_hf}
\end{figure}

At a fixed subspace every backend solves an identical eigenproblem, so a wall-time
difference between them is a property of the eigensolver.
\Cref{fig:time_agg} summarizes wall time against subspace dimension as a median over
molecules, for both datasets; \cref{fig:time_vs_dim,fig:time_vs_dim_hf} show it for each
molecule, one curve per configuration, on the quantum-sampled and synthetic datasets
respectively. The GPU-mode configurations, \texttt{torch-sci} and \texttt{sbd},
are the fastest at nearly every subspace. The hybrid ones (\texttt{arpack},
\texttt{lobpcg}, \texttt{primme}), which share their matvec kernel with
\texttt{torch-sci} but run the iteration on the host (\cref{sec:families}), are slower
than the fastest GPU configuration by a median \num{3.0}$\times$ (\texttt{lobpcg}),
\num{4.0}$\times$ (\texttt{primme}) and \num{10}$\times$ (\texttt{arpack}) on the
quantum-sampled dataset, and \num{2.4}$\times$, \num{3.7}$\times$ and \num{7.0}$\times$
on the synthetic. \texttt{lobpcg} is faster than every CPU configuration
(\texttt{pyscf}, \texttt{pyscf\_davidson}, \texttt{dice}, and \texttt{torch-sci} and
\texttt{sbd} on CPU) at \num{104} of \num{115} quantum-sampled and \num{119} of
\num{122} synthetic subspaces, \texttt{arpack} at only \num{64} of \num{108} and
\num{84} of \num{112}. The fastest CPU configuration is \num{14}$\times$ and
\num{16}$\times$ slower than the fastest GPU one. The GPU and hybrid curves all
steepen at the largest subspaces, their log--log slope rising from about 1 or below
to \num{1.3}--\num{1.7}. The spin penalty costs \texttt{torch-sci} on GPU a median
\num{2.1}$\times$ and \num{2.2}$\times$ in time, and \texttt{pyscf} little
(\num{1.14}$\times$ on the quantum-sampled dataset).

\texttt{torch-sci} on GPU is the fastest solver at \num{69} of the \num{119} subspaces it ran on the quantum-sampled dataset and \num{100} of \num{127} on the synthetic one, and \texttt{sbd} on GPU is fastest at all of the rest. A hybrid is fastest only at the five subspaces where neither returned a converged result: \texttt{lobpcg} on the three largest quantum-sampled subspaces of \fefours{}, and \texttt{primme} on the two largest synthetic subspaces of \fefours{}. The median time of \texttt{sbd} is within \num{1.2}$\times$ of \texttt{torch-sci} on both datasets.

\subsection{Largest subspace, and what limits it}\label{sec:res_reach}

\begin{figure}[t]
  \centering
  \includegraphics[width=\textwidth]{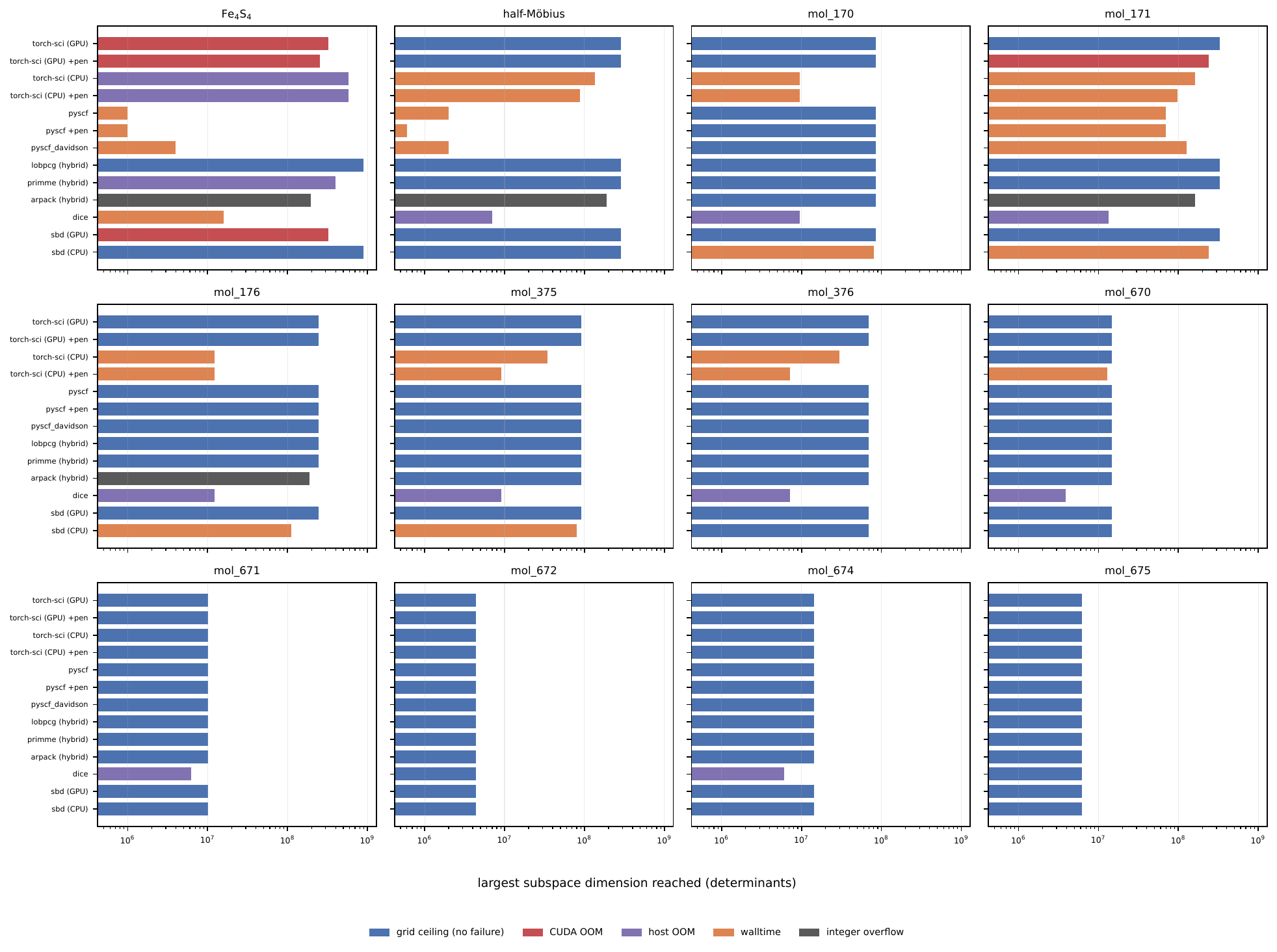}
  \caption{Largest subspace solved successfully per molecule and configuration,
  quantum-sampled dataset. Bar length is the largest converged run; color is the
  reason the next, larger size in the ladder failed. Blue bars had no failure: they
  completed the TPB subspace ladder obtained using all the valid bitstrings for that molecule, so they are lower bounds on capacity, not limits. ``Integer overflow''
  marks a 32-bit integer overflow in the benchmarked release (Supporting
  Information~\ref{app:limits}). Note that wall-clock termination (orange) is more
  common than either memory limit.}
  \label{fig:reach}
\end{figure}

\begin{figure}[t]
  \centering
  \includegraphics[width=\textwidth]{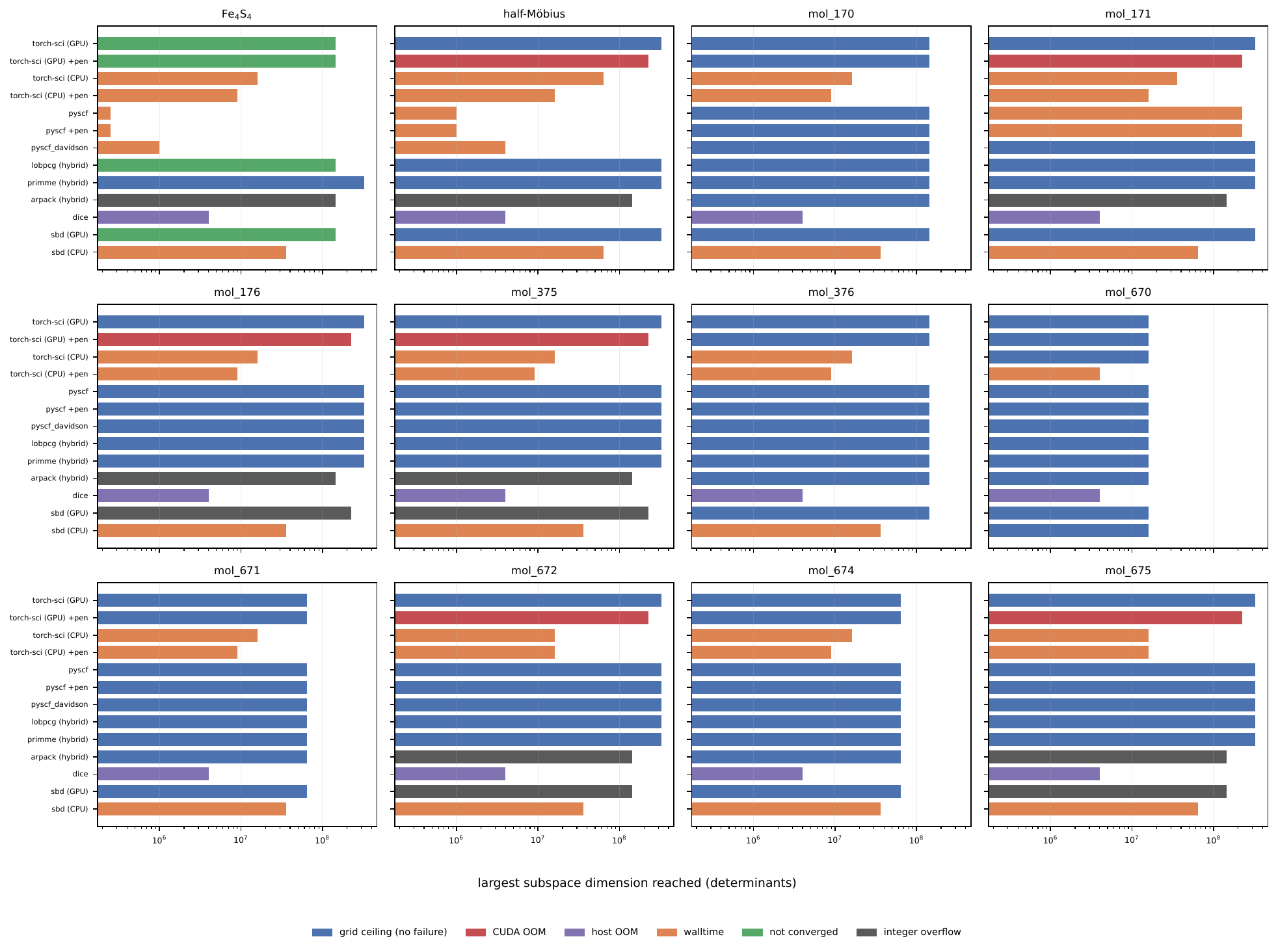}
  \caption{Largest subspace solved successfully per molecule and configuration,
  synthetic dataset. Bar length is the largest converged run; color is the reason
  the next, larger size failed, with blue for a completed ladder. Conventions as in
  \cref{fig:reach}. Because the subspace dimensions are chosen rather than inherited from the
  data, a bar ending early is directly comparable across systems.}
  \label{fig:reach_hf}
\end{figure}

\Cref{fig:reach,fig:reach_hf} report, for the quantum-sampled and synthetic
datasets respectively, the largest subspace each configuration solved successfully
on each molecule. The bar length is always a successful, converged run; the color
says why the next, larger size in the ladder was not reached. A non-blue bar
means the next size failed, and the color gives the cause; a blue bar means no
next size failed, because the ladder was complete. The wall-clock budget behind the orange bars consists of two caps (\cref{sec:methods}): \SI{6}{\hour} on a single timed solve and \SI{24}{\hour} on everything run at one subspace size, so a configuration stops when either is exceeded. A blue bar in the quantum-sampled dataset means that no larger subspace was available, because all valid samples for that molecule were used. In the synthetic dataset, it means we either completed the maximum evaluated subspace of $\nalpha=\num{18000}$ ($\dsub=3.24\times10^{8}$ determinants in TPB space), or reached the \ac{fci} space for that molecule.

On the quantum-sampled dataset, for \fefours{},
\texttt{lobpcg} and \texttt{sbd} on CPU completed the largest subspace, $8.99\times10^{8}$ determinants, exhausting the valid bitstrings rather than failing,
so their capacity is only a lower bound.
\texttt{torch-sci} on CPU stopped after $5.76\times10^{8}$ on host memory and its
GPU configuration after $3.24\times10^{8}$ on GPU memory (\cref{sec:methods}).
On the synthetic dataset, \texttt{torch-sci} on GPU completes the subspace ladder on
\num{11} molecules and stops on \fefours{} when it fails to converge at
$2.25\times10^{8}$; the penalized \texttt{torch-sci} twin runs out of GPU memory on
six molecules. \texttt{sbd} completes it on seven: it fails to converge on
\fefours{}, and on four molecules it hits an integer overflow in the build we
benchmarked, as does \texttt{arpack} on four quantum-sampled and seven synthetic
molecules (Supporting Information~\ref{app:limits}).

Across the
quantum-sampled dataset \num{27} (molecule, solver configuration) pairs terminated on wall time against \num{12} on
host memory and \num{4} on GPU memory, and \num{42} against \num{12} and \num{6} on the synthetic one, so the most common limit on reach is
\emph{time}. \texttt{pyscf} on \fefours{} is typical: it stops three orders of
magnitude short of \texttt{lobpcg} not because memory ran out but because one solve
took more than \SI{2}{\hour} and the next subspace exceeded the \SI{6}{\hour} cap. Much of
the GPU and hybrid configurations' apparent reach advantage is therefore their speed advantage
expressed through a fixed time budget. This also shows why the failure mode and assumptions such as the time budget must be reported.

Genuine memory ceilings are informative where they do appear. On the quantum-sampled dataset \texttt{torch-sci} and \texttt{sbd} on GPU ran out of GPU memory only on \fefours{}, and the penalized \texttt{torch-sci} twin also on \texttt{mol\_171}; there, \texttt{lobpcg}, which keeps its vectors in host memory, went further (\cref{sec:res_memory}).

A third limit belongs to the molecule rather than the solver: the half-string pool
saturates at $\binom{\norb}{\nel}$, so its square bounds the
product subspace at $1.9\times10^{7}$ for \texttt{mol\_670} against
$8.9\times10^{15}$ for \fefours{}. On the smaller organics that bound is small enough to be a limiting factor.

\texttt{dice} fails on host memory on nine of the twelve quantum-sampled molecules and on all twelve synthetic ones.
\texttt{lobpcg} and \texttt{primme} complete the ladder on every molecule of both datasets, except \texttt{primme} on \fefours{} (quantum-sampled, host memory) and \texttt{lobpcg} on \fefours{} (synthetic, not converged).

\subsection{How well do the backends agree on energy and spin contamination?}\label{sec:res_quality}

No configuration returns a worse energy while reporting convergence. The one case that did, \texttt{sbd} on GPU at six of its largest synthetic subspaces, comes from an integer limit in the upstream code at the top of our range, and those results are excluded (see Supporting Information~\ref{app:limits} for details). The energies agree to within \SI{1.2e-4}{\milli\hartree}, apart from the spin-penalized configurations, which by design may report a higher energy and lower spin contamination.

\begin{figure}[t]
  \centering
  \includegraphics[width=\textwidth]{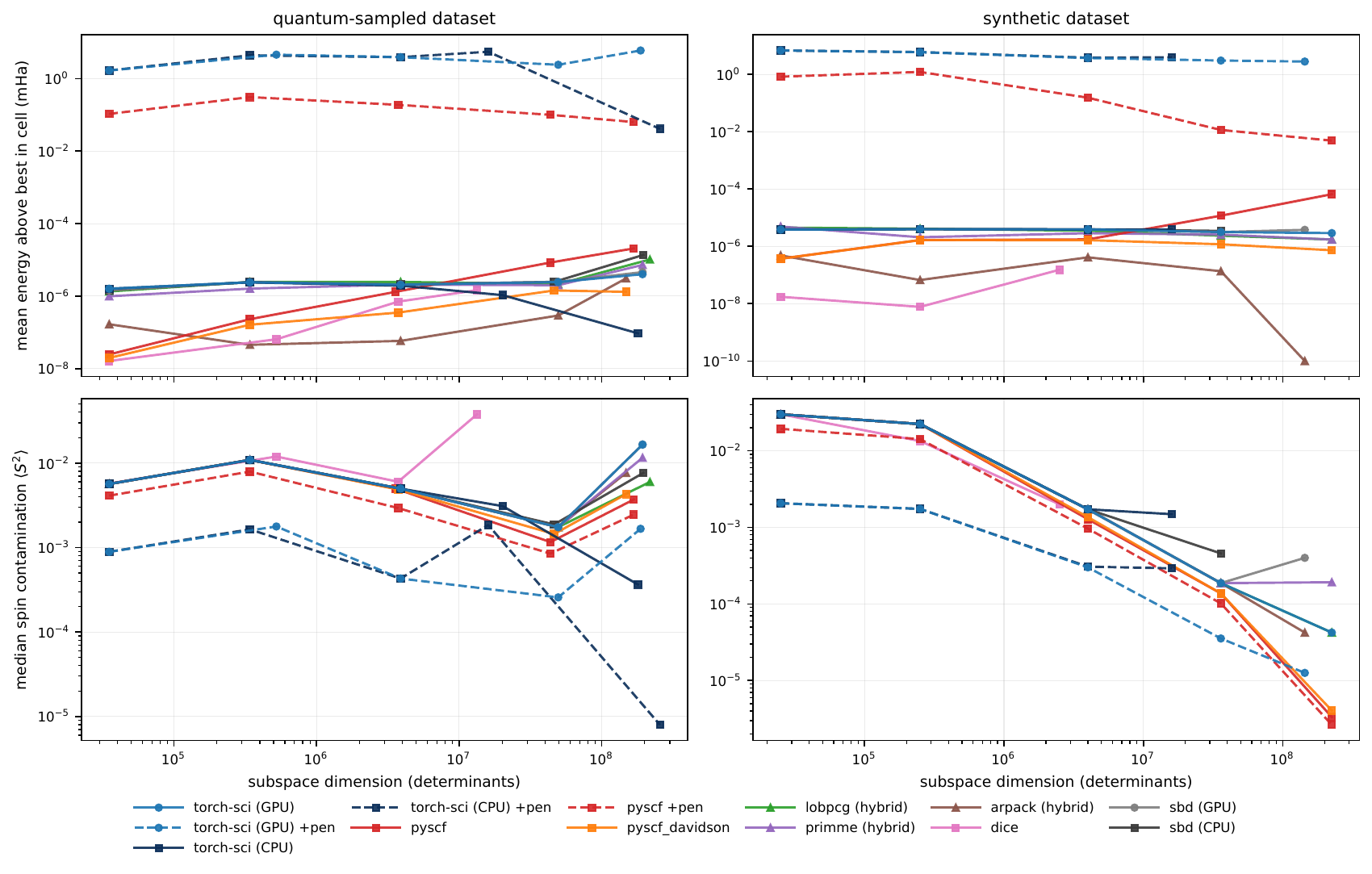}
  \caption{Energy deviation (top) and spin contamination (bottom) against subspace
  dimension, quantum-sampled (left) and synthetic (right) datasets. Each marker
  summarizes the cells in one decade of dimension, placed at their median dimension:
  the mean over molecules for energy, the median for spin contamination. Energy is
  relative to the lowest obtained in the same (molecule, dimension) cell. Only
  results their backend reports as converged are shown. Spin contamination should
  be zero for these closed-shell ground states.}
  \label{fig:accuracy}
\end{figure}

\Cref{fig:accuracy} plots the deviation from the lowest energy obtained and the spin contamination, against subspace dimension, per
backend configuration. The unpenalized configurations deviate by \num{e-10} to \num{1.2e-4}\,\si{\milli\hartree}. The other penalized configurations sit higher: \texttt{pyscf} by a median of \SI{0.08}{\milli\hartree} on the quantum-sampled data and \SI{0.02}{\milli\hartree} on the synthetic (at most \SI{2.0}{} and \SI{8.4}{\milli\hartree}), \texttt{torch-sci} on GPU by a median of \SI{1.3}{\milli\hartree} and \SI{0.7}{\milli\hartree}, and on CPU by \SI{1.6}{\milli\hartree} and \SI{1.5}{\milli\hartree} (both at most \SI{22}{} and \SI{25}{\milli\hartree}). Energy is plotted as the
mean over molecules, so that a disagreement confined to a few of them still shows. The curves that separate are the spin-penalty variants, which never fall \emph{below} their
unpenalized twins by more than numerical noise (\SI{2e-6}{\milli\hartree}), because the solve is constrained to the singlet sector, excluding the marginally contaminated state the unpenalized solve settles on. 
Spin contamination behaves differently. On the quantum-sampled data it shows no consistent
trend with dimension: the median $\langle S^2\rangle$ of the unpenalized configurations stays
between \num{2e-3} and \num{1e-2} in every decade from $10^{4}$ to above $10^{8}$ determinants. On the synthetic
data it falls, from \num{3e-2} to \num{4e-5}, steadily on the ten organic
molecules, while on \fefours{} and the \halfmobius{} molecule it stays near \num{0.2} and \num{0.1} at every dimension. A possible explanation is that as $\nalpha$ grows the synthetic string sets approach each
molecule's complete pool, where a product space is closed under spin, while the two large
systems stay far from it.
The \texttt{torch-sci} penalized configurations reach lower spin contamination than other solvers' penalized counterparts, although with a larger energy deviation.

\subsection{Memory}\label{sec:res_memory}

\begin{figure}[t]
  \centering
  \includegraphics[width=\textwidth]{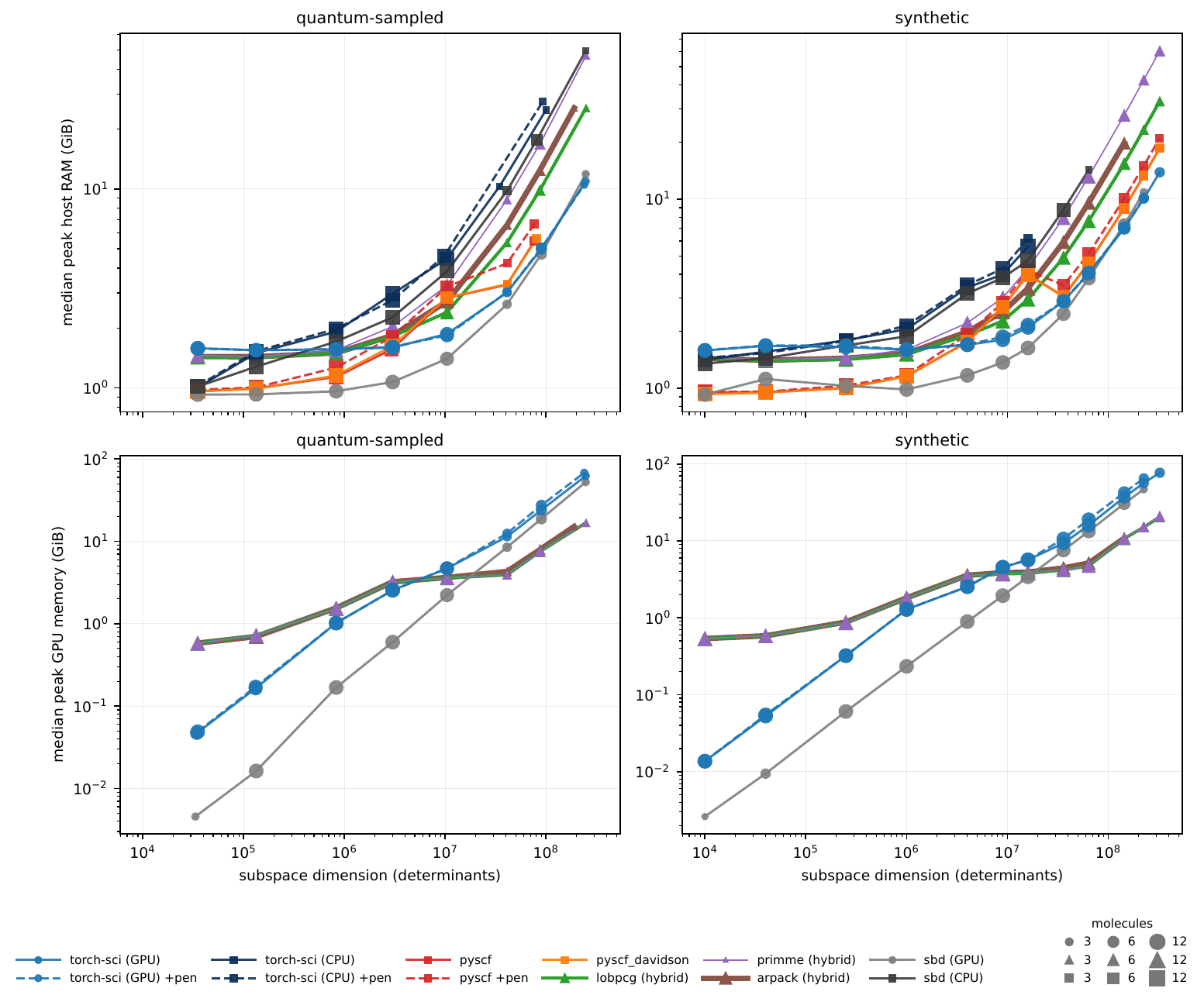}
  \caption{Median peak host RAM (top) and GPU memory (bottom) over molecules against
  subspace dimension, quantum-sampled (left) and synthetic (right) datasets.
  Aggregation, marker areas and line styles as in \cref{fig:time_agg}.
  \texttt{dice} is omitted from host memory, its solver running in a separate
  process that the measurement does not capture; GPU memory shows GPU and hybrid
  configurations only. \texttt{arpack}, \texttt{lobpcg} and \texttt{primme} share
  the GPU matvec and often coincide; they are drawn wide, medium and narrow so
  that a coincident stretch shows all three colors. GPU memory is polled every
  \SI{0.1}{\second}, so at the smallest subspaces, where solves take under a
  second, the \texttt{torch-sci} and \texttt{sbd} readings understate the peak.}
  \label{fig:memory_agg}
\end{figure}

\begin{figure}[p]
  \centering
  \includegraphics[width=\textwidth]{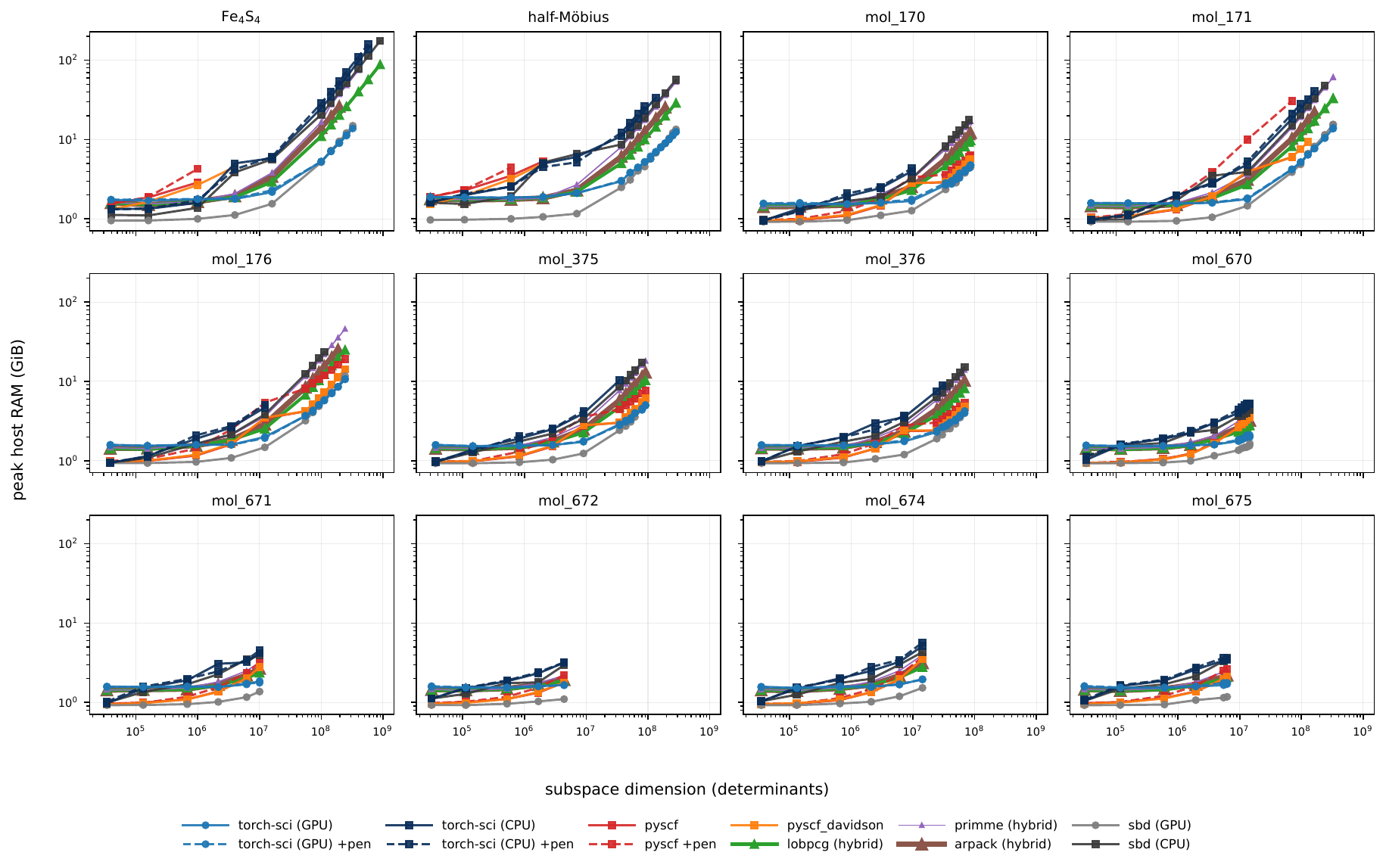}
  \caption{Peak host RAM against subspace dimension, quantum-sampled dataset, per
  molecule. Layout and conventions as in \cref{fig:time_vs_dim}. \texttt{dice} is
  omitted: its solver runs in a separate process that the host-memory measurement
  does not capture.}
  \label{fig:memory_host}
\end{figure}

\begin{figure}[p]
  \centering
  \includegraphics[width=\textwidth]{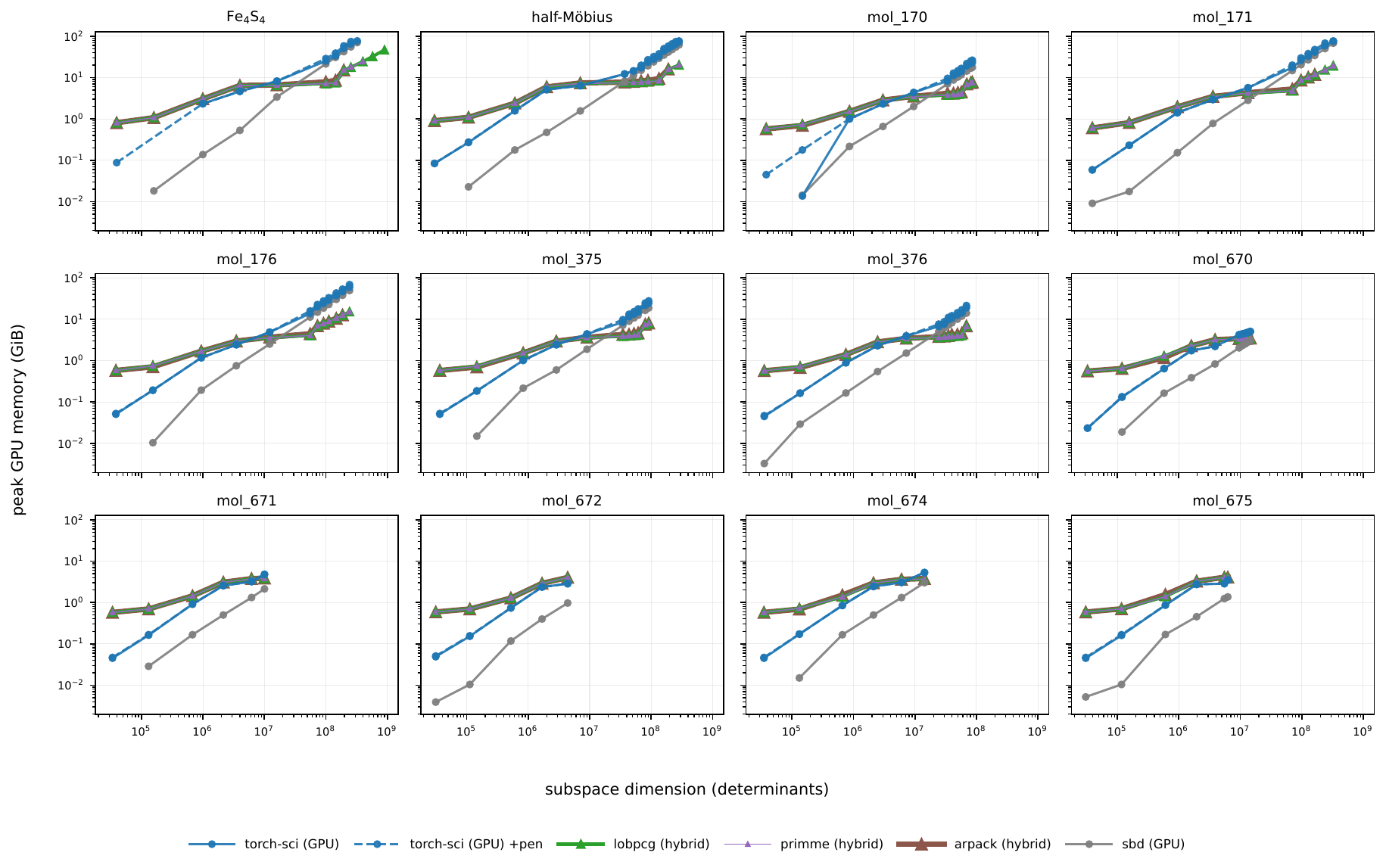}
  \caption{Peak GPU memory against subspace dimension, quantum-sampled dataset, per
  molecule. GPU and hybrid configurations only.
  \texttt{arpack}, \texttt{lobpcg} and \texttt{primme} share the GPU matvec and
  their curves often coincide; they are drawn wide, medium and narrow so that a
  coincident stretch shows all three colors. Conventions otherwise as in
  \cref{fig:memory_host}.}
  \label{fig:memory_vram}
\end{figure}

\begin{figure}[p]
  \centering
  \includegraphics[width=\textwidth]{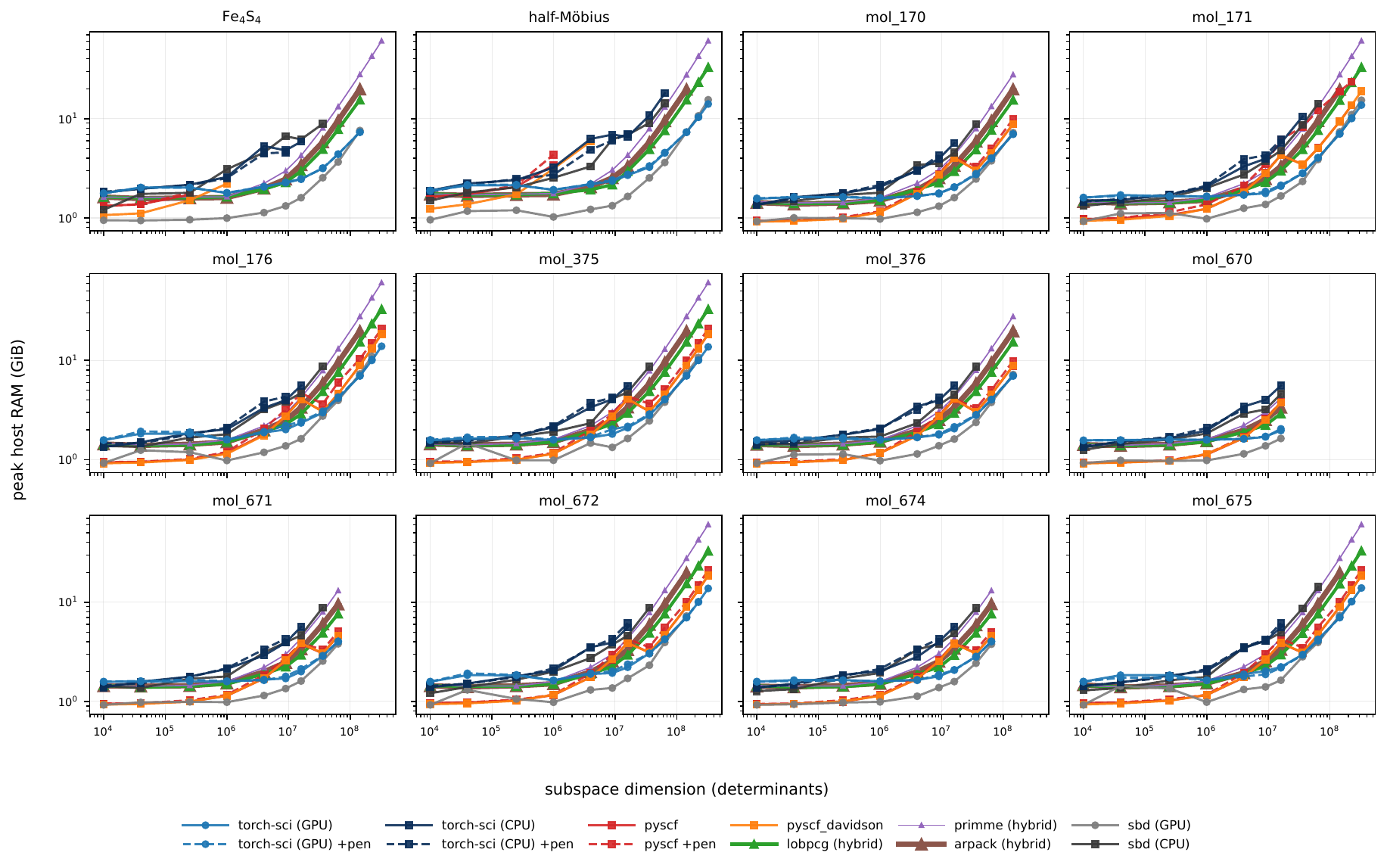}
  \caption{Peak host RAM against subspace dimension, synthetic dataset. Conventions
  as in \cref{fig:memory_host}.}
  \label{fig:memory_host_hf}
\end{figure}

\begin{figure}[p]
  \centering
  \includegraphics[width=\textwidth]{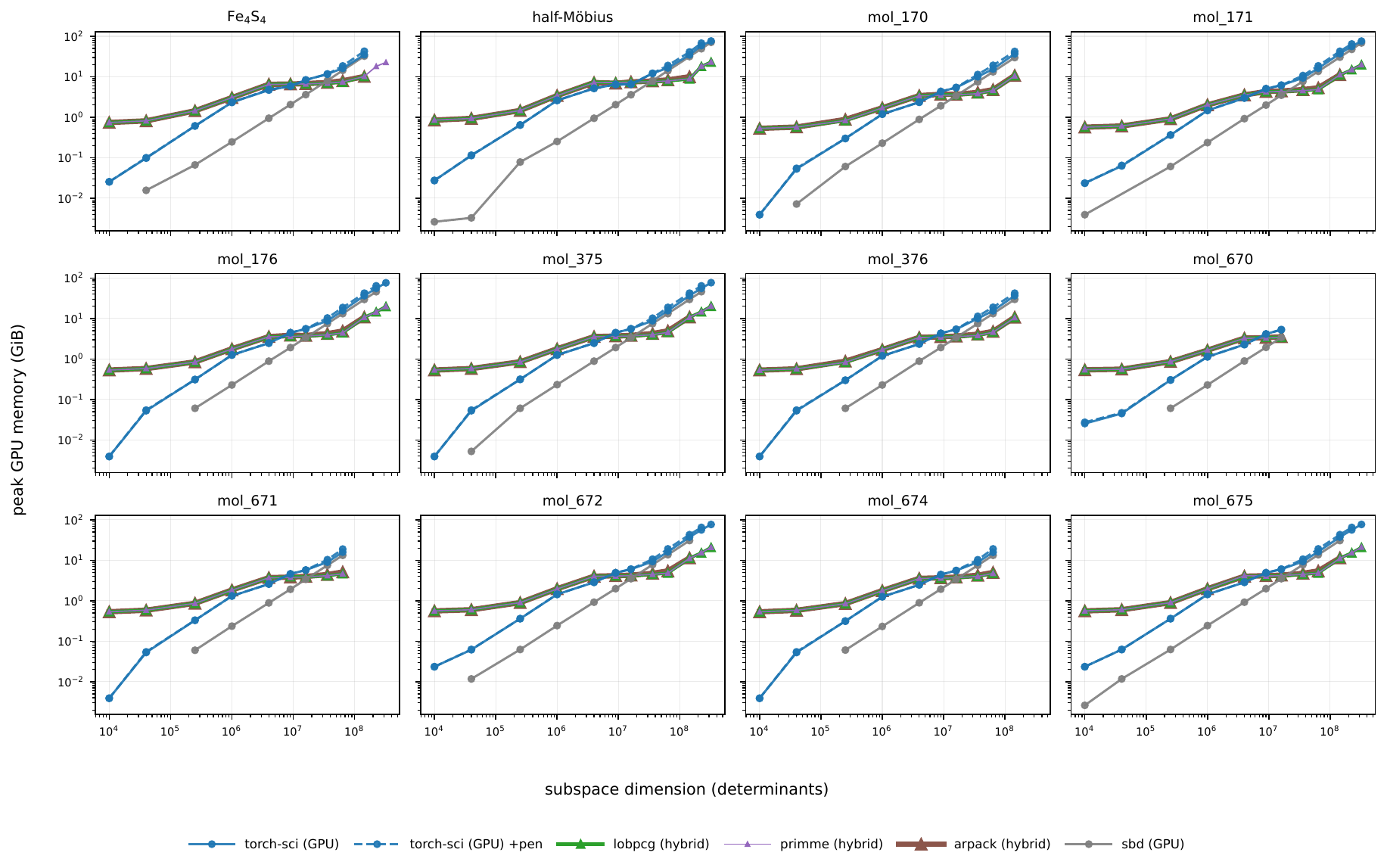}
  \caption{Peak GPU memory against subspace dimension, synthetic dataset.
  Conventions as in \cref{fig:memory_vram}.}
  \label{fig:memory_vram_hf}
\end{figure}

\Cref{fig:memory_agg} summarizes peak host RAM and peak GPU memory against subspace
dimension as medians over molecules, for both datasets.
\Cref{fig:memory_host,fig:memory_vram} show them for each molecule of the quantum-sampled dataset, on the same per-molecule
grid as \cref{fig:time_vs_dim}; \cref{fig:memory_host_hf,fig:memory_vram_hf} are the
synthetic counterparts. 

At a fixed molecule and subspace dimension, peak host memory varies across backends by a median factor of 3.3 on the quantum-sampled dataset and 3.2 on the synthetic, against 170 and 200 for wall time (\texttt{dice} excluded; see \cref{fig:memory_host,fig:memory_host_hf}). The largest host footprints are those of \texttt{sbd} and \texttt{torch-sci} on CPU, which reach \SI{176}{} and \SI{160}{\gibi\byte} (penalized) on the quantum-sampled \fefours{} data.

On the quantum-sampled dataset, only \num{4} of
\num{72} GPU and hybrid runs ran out of GPU memory: \num{3} \texttt{torch-sci} and \num{1} \texttt{sbd}. The rest either stopped for
another reason or reached the end of their subspace ladder, which on six of the
twelve molecules is limited by the number of distinct bitstrings that survive
particle-number filtering (Supporting Information~\ref{app:ladders}).

Compared at the same subspace dimension, peak GPU memory follows where each backend
keeps the vectors its iteration works on (\cref{sec:methods}). \texttt{arpack},
\texttt{lobpcg} and \texttt{primme} keep them in host memory and send only the
matvec to the GPU; \texttt{torch-sci} and \texttt{sbd} keep them on the GPU. Below
about $10^{7}$ determinants the first three use the most GPU memory; below $10^{5}$
this is a fixed allocation of about \SI{0.6}{\gibi\byte}. At large subspaces they use the least.
On the four molecules that go beyond $10^{8}$, at the deepest subspace reached by
\texttt{torch-sci}, \texttt{sbd} and \texttt{lobpcg} alike, \texttt{lobpcg} uses
\num{3.6}--\num{4.0}$\times$ less GPU memory than \texttt{torch-sci}
(\SI{17.8}{} against \SI{64.8}{\gibi\byte} on \fefours{} at
$2.56\times10^{8}$), and \texttt{sbd} uses \SIrange{10}{17}{\percent} less GPU memory than \texttt{torch-sci}. The memory
\texttt{lobpcg} saves on the GPU shows up on the host instead:
\SI{25}{}--\SI{33}{\gibi\byte} there, against \SI{11}{}--\SI{14}{\gibi\byte} for
\texttt{torch-sci}. This is how \texttt{lobpcg} reached $8.99\times10^{8}$
determinants on \fefours{} with \SI{46.6}{\gibi\byte} of GPU memory.

\subsection{Assembled versus matrix-free Hamiltonian}\label{sec:res_fulqrum}

\begin{figure}[t]
  \centering
  \includegraphics[width=\textwidth]{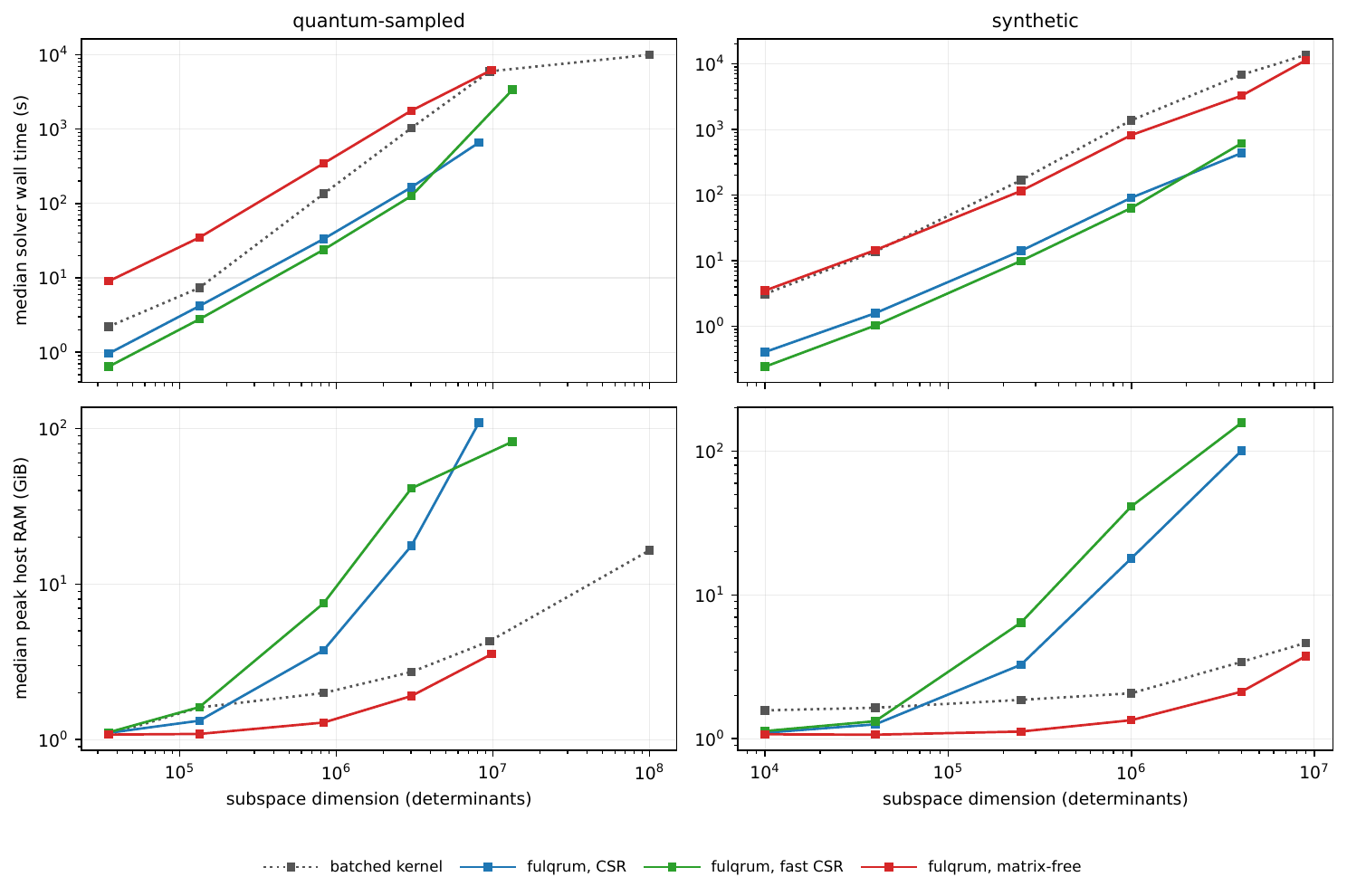}
  \caption{\texttt{arpack}, \texttt{lobpcg} and \texttt{primme} on CPU with the
  \texttt{fulqrum} Hamiltonian in its three modes (solid), against the batched PyTorch
  kernel (dotted); quantum-sampled (left) and synthetic (right) datasets. Each line pools
  the three solvers: each point is the median over all (molecule, solver) results in its
  dimension bin. Top: median wall time against subspace dimension. Bottom: median peak
  host RAM. Dimensions are binned and points pool at least three molecules, as in
  \cref{fig:time_agg}.}
  \label{fig:fulqrum}
\end{figure}

\Cref{fig:fulqrum} compares the three \texttt{fulqrum} modes with the batched kernel,
under \texttt{arpack}, \texttt{lobpcg} and \texttt{primme} on CPU; the modes are described in
\cref{sec:matfree}.
Energies agree with the batched kernel to \SI{1.1e-5}{\milli\hartree}. Above $10^{6}$
determinants, \ac{csr} makes each solve a median \num{7.2} times faster than the batched
kernel on the quantum-sampled data and \num{15} times on the synthetic, at \num{8.1} and
\num{11} times its peak host memory, reaching \SI{176}{\gibi\byte}; fast \ac{csr} is
another \numrange{1.4}{1.5} times faster, at twice the memory of \ac{csr}. Under the
\SI{200}{\gibi\byte} cap, both assembled modes end at or below $1.6\times10^{7}$
determinants, on host memory in 63 (\ac{csr}) and 66 (fast \ac{csr}) of their 72 scans.

Matrix-free uses less memory than the batched kernel (a median \num{0.77} and
\num{0.67} times, at most \SI{9}{\gibi\byte}) and never stops on memory, only on wall
time or at the end of the subspace ladder. On the organic molecules above $10^{6}$
determinants its wall time is comparable to or shorter than the batched kernel's (a median \num{0.81}
and \num{0.47} times its time on the quantum-sampled and synthetic datasets,
respectively); on \fefours{} and the \halfmobius{} molecule it is slower, by up to
\num{200} times on quantum-sampled \fefours{}. On the synthetic dataset it therefore
reaches $1.6\times10^{7}$ determinants on the ten organic molecules, against
$4\times10^{6}$ for \ac{csr}, while on the two large systems \ac{csr} reaches further on
both datasets.

Matrix-free \texttt{fulqrum} is thus comparable to the batched kernel on the synthetic
dataset (a median \num{0.76} times its time across the bins of \cref{fig:fulqrum}) and
slower on the quantum-sampled one (\num{2.6} times), where \fefours{} and the \halfmobius{} molecule weigh in.

Storing the Hamiltonian thus trades a speed-up of \numrange{7}{15} times for a hard
memory ceiling. All backends benchmarked here except \texttt{dice} are matrix-free and
avoid that ceiling.

\section{Choosing a solver}\label{sec:decision}
The following recommendations are based on the measurements and on the characteristics of the solvers.

\subsection{If you have a GPU}

Use \texttt{torch-sci} on GPU. Between $10^{5}$ and $10^{7}$ determinants it is the
fastest configuration at most subspaces on both datasets (36 of 47 quantum-sampled and 43 of 48 synthetic ones). At smaller
subspaces, where solves take under a second, \texttt{sbd} is often faster, and
above $10^{7}$ the two are within about 10\% on the quantum-sampled data. At the six largest synthetic
subspaces, above $2\times10^{8}$ determinants, \texttt{sbd} on GPU reaches a known integer
limit in its upstream release, and we exclude those results (Supporting Information~\ref{app:limits}).

\texttt{torch-sci} on GPU also reaches the largest or near-largest subspace on most
systems. The exception is a subspace larger than one device holds: \texttt{torch-sci} ran
out of GPU memory beyond about $3.2\times10^{8}$ determinants on quantum-sampled
\fefours{}, as did \texttt{sbd}, which needs somewhat less GPU memory.
\texttt{lobpcg}, which keeps its vectors in host memory and needs 3--4$\times$ less
GPU memory (\cref{sec:res_memory}), went further, up to
$8.99\times10^{8}$ determinants, at 13$\times$ the wall time per solve at
the largest subspace both completed (1.6--3.3$\times$ on the other molecules).
\texttt{torch-sci} also provides a distributed-memory mode that splits one subspace
across several GPUs (Supporting Information~\ref{app:torchsci}); it is designed for
exactly this case but is not benchmarked here.

Finally, \texttt{torch-sci} is the only backend combining GPU support, an operator-level spin
penalty, 1- and 2-\acs{rdm}s, multi-root support, both subspace basis modes and complex
Hermitian integrals.

\subsection{If you do not have a GPU}

On CPU, the best backend depends on the size of the active space, not only on the
subspace. On the ten organic molecules (16--22 orbitals), \texttt{pyscf\_davidson}
is the fastest CPU backend above about $10^{7}$ determinants: at the same subspace it is
a median 1.1 times faster than \texttt{pyscf} on the quantum-sampled data and 1.3 times on
the synthetic, and around 26 times faster than \texttt{torch-sci} on CPU on both; both apply an operator-level spin penalty and can return full
\acs{rdm}s, which \texttt{pyscf} builds after every solve. On the two large active
spaces, \fefours{} (36 orbitals) and the \halfmobius{} molecule (40 orbitals), the PySCF
backends are two to three orders of magnitude slower than \texttt{sbd} and
\texttt{torch-sci} on CPU and stop below $5\times10^{6}$ determinants, against
$10^{8}$--$10^{9}$ for those two. For large active spaces on CPU, use \texttt{sbd}
or \texttt{torch-sci}. At small subspaces \texttt{torch-sci} and \texttt{sbd} on CPU
are faster on every molecule.
\texttt{torch-sci} on CPU gives up most of its GPU advantage: it is a median of
\num{106}$\times$ slower than on GPU on the quantum-sampled data and
\num{225}$\times$ on the synthetic (\cref{sec:res_equal}). Its design
trades arithmetic for memory, which pays only where arithmetic is cheap. On CPU,
no single backend reaches furthest on every molecule. On the two large active spaces,
\texttt{sbd} and \texttt{torch-sci} on CPU both go well past $10^{8}$ determinants on
host memory, \texttt{sbd} one or two ladder steps further ($8.99\times10^{8}$ against
$5.76\times10^{8}$ on quantum-sampled \fefours{}); on the organic molecules the PySCF
backends reach as far or further.

\subsection{If you need several eigenpairs}

While this benchmark focuses on the ground state, every backend except \texttt{sbd} supports multi-root solves. In all of them the cost per iteration grows roughly with the number of roots. 

\subsection{If you need a specific spin sector}

Prefer a solver with an operator-level spin penalty: \texttt{pyscf}, \texttt{pyscf\_davidson} or
\texttt{torch-sci}. This is particularly important when many states of other spins lie below the target; the library eigensolvers oversolve and discard roots with wrong spin, so their cost grows with the target's distance from the bottom.
\texttt{sbd} and \texttt{dice} cannot target a sector at all. Of the penalized
configurations, \texttt{torch-sci}'s reach the lowest spin contamination, at a larger
energy offset than \texttt{pyscf}'s (\cref{sec:res_quality}).

\subsection{If the subspace is not a product space}

Use one of the five backends with \ac{gdb} mode support (\cref{tab:solver_features}). 
Input prepared for TPB must not be reused here: deduplicating each spin separately separates every α half from the β half it was measured with, so a GDB solver silently diagonalizes a different subspace. In GDB mode, deduplication should be applied to whole determinants, keeping each α half paired with its own β half.

\subsection{Summary}

\Cref{tab:decision} collects the recommendations above.

\begin{table}[htbp]
  \centering
  \caption{Solver selection by requirement.}
  \label{tab:decision}
  \small
  \begin{tabularx}{\textwidth}{lX}
    \toprule
    requirement & recommendation \\
    \midrule
    GPU available, ground state & \texttt{torch-sci} (GPU), fastest at most subspaces; \texttt{sbd} within $\sim\!1.2\times$ \\
    subspace beyond one device & \texttt{lobpcg}, reached $8.99\times10^{8}$, 1.6--13$\times$ slower per solve; or \texttt{torch-sci} distributed over several GPUs (not benchmarked) \\
    CPU only, small active space, large subspace & \texttt{pyscf\_davidson} or \texttt{pyscf}, fastest CPU backends above $\sim\!10^{7}$ determinants on 16--22 orbitals, operator-level spin penalty, full \acs{rdm}s \\
    CPU only, large active space & \texttt{sbd} or \texttt{torch-sci} (CPU); PySCF is 2--3 orders of magnitude slower on 36--40 orbitals \\
    CPU only, maximum reach & large active space: \texttt{sbd} or \texttt{torch-sci} (CPU); small active space: \texttt{pyscf\_davidson} or \texttt{pyscf} \\
    several eigenpairs & any backend except \texttt{sbd}; not benchmarked here \\
    deep spin sector & operator-level spin penalty: \texttt{pyscf}, \texttt{pyscf\_davidson}, \texttt{torch-sci} \\
    non-product subspace & \acs{gdb} mode (\cref{tab:solver_features}); not benchmarked here \\
    \acs{rdm}s required & \texttt{pyscf}, \texttt{pyscf\_davidson}, \texttt{torch-sci}, or any library eigensolver \\
    minimal install effort & any backend except \texttt{sbd} and \texttt{dice} (\cref{tab:install}) \\
    \bottomrule
  \end{tabularx}
\end{table}

\section{Limitations}\label{sec:limitations}
These limitations should be taken into account when interpreting the conclusions and recommendations of \cref{sec:decision}.

\paragraph{Subspace reach is mostly a time limit, not a capacity limit.}
A wall-clock budget terminated \num{27} of the \num{156} quantum-sampled pairs
against \num{16} memory terminations, and \num{42}
against \num{18} on the synthetic dataset, so a large share of the reported reach
differences are the speed differences of \cref{sec:res_equal} re-expressed through
a fixed budget. With a longer budget the slower backends would reach larger subspaces.

\paragraph{One hardware configuration.}
All measurements in the main text used one cluster of Cascade Lake hosts with A100-SXM4-\SI{80}{\giga\byte}
GPUs, and each GPU configuration a single GPU. The cluster allocates 8 cores and
\SI{100}{\gibi\byte} of host memory per GPU; GPU configurations used one such
allocation, and the CPU configurations two, for more cores and memory, since they
hold the whole problem in host memory. A host-memory stop is therefore not
comparable between GPU and CPU configurations. As a limited robustness check, we also repeated part of the quantum-sampled benchmark on a second cluster, for
\fefours{} and the \halfmobius{} molecule only (Supporting Information~\ref{app:second_cluster}); the
GPU and hybrid configurations reach the same largest subspace in \xcReachMatch{} of \xcReachTotal{}
cases there, but it does not remove this limitation.

\paragraph{CPU configurations were not tuned.}
Thread counts and BLAS configuration were left at defaults, \texttt{dice} ran with
a fixed MPI setting. The CPU numbers should be read as default-deployment
performance, not an upper bound.

\paragraph{Only \acs{tpb}, ground state and real integrals are benchmarked.}
Every run requested one eigenpair of a real Hamiltonian in a \ac{tpb} subspace.
\ac{gdb} mode, multi-root solves, complex Hermitian integrals for \ac{soc},
\ac{ghf} or $k$-point problems, the spinless path, multi-GPU execution (batch-parallel and
distributed-memory) and
\acs{rdm} computation are described in Supporting Information~\ref{app:torchsci}
but not measured.
In particular, seven of the eight backends accept a root count, but we
make no claim about how their multi-root run times rank.

\paragraph{The synthetic subspaces are not a standard truncation such as \acs{cisd}.}
A \ac{tpb} subspace pairs every $\alpha$ string with every $\beta$ string. Even if
each string differs from the reference by at most two electrons, pairing an
$\alpha$ double excitation with a $\beta$ double gives a quadruple, so the subspace
contains higher excitations than its construction suggests (\cref{sec:methods}).
The synthetic dataset therefore controls the subspace \emph{dimension} exactly but
does not correspond to a named method, and its energies are not comparable to
published \ac{cisd} values.

\paragraph{Each solver is measured through a common interface}
Every backend is called through the same Python interface (\cref{sec:solvers}), which also adds a
few capabilities of its own: the layer that turns the subspace into
an operator for \texttt{arpack}, \texttt{lobpcg} and \texttt{primme}, and the post-hoc
spin filter, have no upstream counterpart. The interface is a thin wrapper, but it
may not expose every option an upstream project offers, and \texttt{dice} runs as an
external binary called once per batch. Two backends also reach a known 32-bit integer limit in their upstream releases,
above $2\times10^{8}$ determinants, which stops them at their largest subspaces
(Supporting Information~\ref{app:limits}).

\paragraph{Penalized and unpenalized rows answer different questions.}
The penalized configurations target $\spinsq = 0$, a constrained problem that ends
at a higher energy (\cref{sec:methods,sec:res_quality}) and costs up to about twice the
wall time. Comparisons between a penalized and an unpenalized row therefore mix backend
and penalty; the factor is small next to the differences between backends, so it limits
only fine-grained comparisons across the two groups.

\paragraph{Convergence is matched.}
Tolerances and iteration budgets are matched across the backends where their
parameters allow (\cref{sec:solvers}), and the unpenalized energies agree to within \SI{1.2e-4}{\milli\hartree}
(\cref{sec:res_quality}).

\paragraph{Sampling quality is out of scope.}
The subspaces are inputs. We do not evaluate whether the sampled determinants form
a good subspace, how energy converges with subspace size toward the \ac{fci} limit,
or how solver choice interacts with \ac{sqd}'s configuration-recovery loop. Each
call here is a single diagonalization, not a full \ac{sqd} run, so end-to-end
workflow cost will differ.

\section{Conclusions}\label{sec:conclusion}
We benchmarked eight eigensolver backends, in thirteen configurations, on twelve
molecular systems of 16 to 40 spatial orbitals and two datasets: subspaces sampled
from quantum hardware, and synthetic subspaces expanded from the \ac{hf} reference,
whose dimension is set exactly. At every point of the comparison, all backends
received an identical subspace.

Four findings stand out.

\emph{The eigensolver dominates the cost.} At a fixed subspace, wall time spans
two to four orders of magnitude across backends, at each molecule's deepest common subspaces, while
converged ground-state energies agree to numerical noise and peak host memory
varies by a median factor of about three. For any workflow whose inner loop is a
projected diagonalization, the backend is the dominant implementation decision.

\emph{Keeping the whole iteration on the GPU is fastest; keeping only the matvec
there reaches larger subspaces.} \texttt{torch-sci} and \texttt{sbd}, which run in GPU mode with their vectors
and products on the device, are the fastest configurations on both datasets,
\texttt{torch-sci} at most subspaces and \texttt{sbd} within about
\num{1.2}$\times$ of it. \texttt{lobpcg}, a hybrid that keeps its vectors in host memory
and sends only the matvec to the GPU, is 2--4$\times$ slower but needs 3--4$\times$
less GPU memory at large subspaces, and reached the largest single subspace at
$8.99\times10^{8}$ determinants. On CPU the matrix-free design is
counterproductive: \texttt{torch-sci} there is among the slowest configurations
at large subspaces, because trading compute for memory only pays off where
compute is abundant, as on GPU.

\emph{The largest subspace reached must be reported together with the reason a run stopped.} A wall-clock budget
terminated \num{27} of the quantum-sampled runs against \num{16} memory
terminations, and \num{42} against \num{18} on the synthetic dataset. Without that
distinction the results would suggest a large capacity advantage for the GPU
backends; with it, much of that advantage is their speed advantage expressed
through a fixed time budget, and a time-limited workflow may opt for a different solver than a memory-limited one.

\emph{Matrix-free enables larger subspaces.} Assembling the projected
Hamiltonian as a sparse matrix, as \texttt{fulqrum} does, makes each solve
\numrange{7}{15} times faster above $10^{6}$ determinants, but its memory caps the
subspace at about $10^{7}$ determinants under a \SI{200}{\gibi\byte} budget; applied
matrix-free, the same library reaches four times larger synthetic subspaces on the
organic molecules, but it remains slower than the dedicated \acs{sci} solvers on CPU
and reaches no further than them.

\texttt{torch-sci} is presented here, and released open source with \texttt{sci-solvers}, as a candidate GPU-enabled solver. Beyond speed, it combines an operator-level spin penalty, 1- and 2-\acs{rdm}s,
multi-root solves, complex Hermitian and spinless paths, multi-GPU
batch parallelism, distributed-memory solves of one subspace across GPUs, and both the product and explicit-determinant subspace
modes. This benchmark measures its speed, ground-state energy convergence, spin penalty and subspace reach, and compares these with those of the other solvers.

Two of the software packages measured here were built for HPC deployment.
\texttt{sbd} moves the Davidson kernel to GPU-native data structures and scales it
across nodes~\autocite{sbd2026}, and \texttt{fulqrum} separates the construction of the
projected Hamiltonian from the eigensolver for large shared-memory
nodes~\autocite{nation2026fulqrum,fulqrum}. Our measurements are single-node, so
they do not test that scaling; within one node, the results above quantify where
each design pays off. This benchmark provides a common protocol for reading their
trade-offs, and those of the other backends.

Further benchmarking efforts may include a multi-root comparison, a \acs{gdb} study, a multi-GPU scaling curve, and end-to-end \ac{sqd} pipeline measurements. \texttt{torch-sci}'s distributed-memory mode is designed to take a single subspace beyond one GPU's memory limit; measuring how far it reaches and how it scales is left to that work.

\section*{Code and data availability}
The \texttt{sci-solvers} package, including \texttt{torch-sci}, the wrappers for all
benchmarked backends, and the code that runs the benchmark and builds its inputs (the ten
organic molecules' quantum-sampled subspaces from the published dataset, and the synthetic
subspaces), is open source at \scisolversurl{}. The Hamiltonians and quantum
hardware samples of the ten organic molecules are available in the published
dataset~\autocite{schuhmacher2026sqddata}.

\section*{Acknowledgments}
We thank \textcite{roncevic2026halfmobius,piccinelli2026halfmobius} for providing the hardware
samples for the \halfmobius{} molecule and Petar Jurcevic for providing hardware samples for the \fefours{}.

F.Z. acknowledges the funding by NCCR Catalysis (grant number 225147), a National Centre of Competence in Research funded by the Swiss National Science Foundation.

\printbibliography

\begin{appendices}
\section{Molecules}\label{app:molecules}

\Cref{tab:identities} identifies the twelve systems; \cref{tab:molecules} gives their
sizes and the largest subspace reached in each dataset. The \texttt{mol\_}$k$ labels
are the IDs of the published dataset~\autocite{schuhmacher2026sqddata}.

\begin{table}[htbp]
  \centering
  \caption{Chemical identity of the benchmark systems. Names, formulas, classes and
  active spaces of the ten organic molecules are those of the published
  dataset~\autocite{schuhmacher2026sqddata}; \fefours{} is the cluster model and
  active space of \textcite{robledomoreno2025sqd}, and the \halfmobius{}
  molecule is that of \textcite{roncevic2026halfmobius}. Active spaces are (electrons,
  orbitals).}
  \label{tab:identities}
  \small
  \begin{tabular}{llllc}
    \toprule
    label & molecule & formula & class & active space \\
    \midrule
    \fefours{}          & iron--sulfur cluster        & [Fe$_4$S$_4$(SCH$_3$)$_4$]$^{2-}$ & transition-metal cluster & (54e, 36o) \\
    \halfmobius{}       & carbon ring with half-Möbius topology & C$_{13}$Cl$_2$                   & carbon ring              & (36e, 40o) \\
    \texttt{mol\_170}    & thiophene                   & C$_4$H$_4$S       & arene / heteroarene & (22e, 17o) \\
    \texttt{mol\_171}    & 3-methylthiophene           & C$_5$H$_6$S       & arene / heteroarene & (28e, 22o) \\
    \texttt{mol\_176}    & 1,3-thiazole                & C$_3$H$_3$NS      & arene / heteroarene & (22e, 18o) \\
    \texttt{mol\_375}    & 2-chloroacetic acid         & C$_2$H$_3$ClO$_2$ & carboxylic acid     & (24e, 18o) \\
    \texttt{mol\_376}    & 2-fluoroacetic acid         & C$_2$H$_3$FO$_2$  & carboxylic acid     & (22e, 17o) \\
    \texttt{mol\_670}    & methylsulfanylethane        & C$_3$H$_8$S       & sulfur compound     & (22e, 16o) \\
    \texttt{mol\_671}    & 1-methylsulfanylpropane     & C$_4$H$_{10}$S    & sulfur compound     & (28e, 19o) \\
    \texttt{mol\_672}    & 1-methylsulfanylbutane      & C$_5$H$_{12}$S    & sulfur compound     & (32e, 21o) \\
    \texttt{mol\_674}    & ethylsulfanylethane         & C$_4$H$_{10}$S    & sulfur compound     & (26e, 18o) \\
    \texttt{mol\_675}    & 1-ethylsulfanylpropane      & C$_5$H$_{12}$S    & sulfur compound     & (32e, 21o) \\
    \bottomrule
  \end{tabular}
\end{table}

\begin{table}[htbp]
  \centering
  \caption{The twelve benchmark molecules. $\dsub$ is the subspace dimension; the last
  two columns give the largest subspace at which any configuration converged in
  each dataset. Distinct bitstrings are those of the quantum-sampled data surviving
  the particle-number filter. In the synthetic dataset the
  number of distinct $\alpha$ (= $\beta$) strings, $\nalpha$, is chosen directly and
  fixes the subspace at $\dsub = \nalpha^2$ (\cref{sec:methods}).
  \fefours{} and the \halfmobius{} molecule are the strongly correlated hard
  cases; the remainder are drawn from a published 760-molecule
  dataset~\autocite{schuhmacher2026sqddata}.}
  \label{tab:molecules}
  \small
  \begin{tabular}{lrrrrrr}
\toprule
system & $N_{\mathrm{orb}}$ & electrons per spin & qubits & distinct bitstrings & max $D$ (quantum-sampled) & max $D$ (synthetic) \\
\midrule
\fefours{} & 36 & 27 & 72 & \num{21298} & \num{8.99e+08} & \num{3.24e+08} \\
\halfmobius{} & 40 & 18 & 80 & \num{76643} & \num{2.84e+08} & \num{3.24e+08} \\
\texttt{mol\_170} & 17 & 11 & 34 & \num{12930} & \num{8.56e+07} & \num{1.44e+08} \\
\texttt{mol\_171} & 22 & 14 & 44 & \num{12070} & \num{3.27e+08} & \num{3.24e+08} \\
\texttt{mol\_176} & 18 & 11 & 36 & \num{25945} & \num{2.43e+08} & \num{3.24e+08} \\
\texttt{mol\_375} & 18 & 12 & 36 & \num{11365} & \num{9.13e+07} & \num{3.24e+08} \\
\texttt{mol\_376} & 17 & 11 & 34 & \num{30356} & \num{6.87e+07} & \num{1.44e+08} \\
\texttt{mol\_670} & 16 & 11 & 32 & \num{10234} & \num{1.46e+07} & \num{1.60e+07} \\
\texttt{mol\_671} & 19 & 14 & 38 & \num{2879} & \num{1.00e+07} & \num{6.40e+07} \\
\texttt{mol\_672} & 21 & 16 & 42 & \num{1827} & \num{4.38e+06} & \num{3.24e+08} \\
\texttt{mol\_674} & 18 & 13 & 36 & \num{3928} & \num{1.43e+07} & \num{6.40e+07} \\
\texttt{mol\_675} & 21 & 16 & 42 & \num{2165} & \num{6.27e+06} & \num{3.24e+08} \\
\bottomrule
\end{tabular}

\end{table}

\section{Subspaces in each dataset}\label{app:ladders}

\begin{figure}[htbp]
  \centering
  \includegraphics[width=\textwidth]{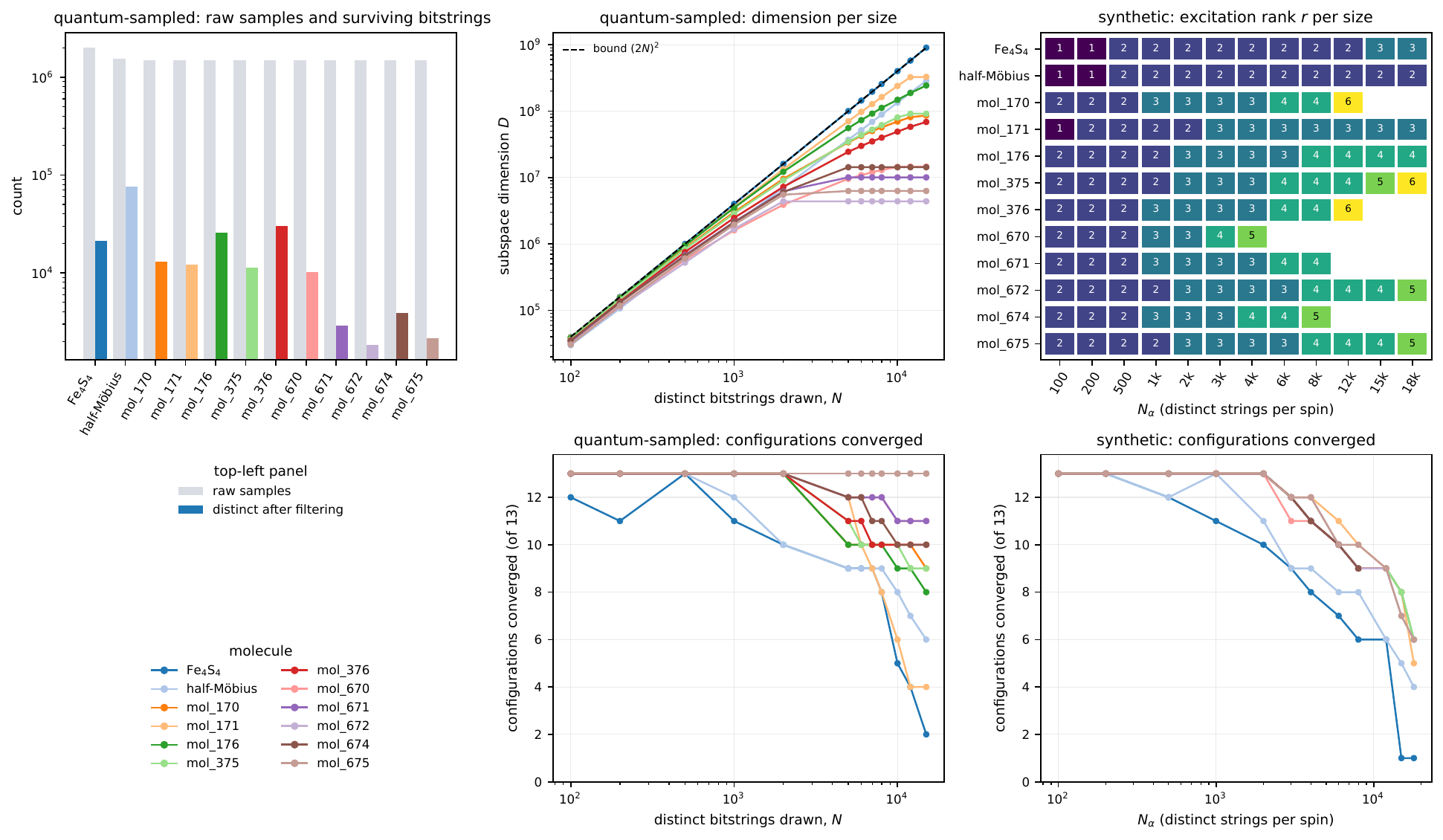}
  \caption{How the datasets are built. Top left: quantum-sampled raw samples and distinct bitstrings
  surviving the particle-number filter, per molecule. Top
  middle: quantum-sampled subspace dimension against the number of bitstrings
  drawn. Spin symmetrization pools the $\alpha$ and $\beta$ halves of every
  bitstring into one set used for both spins, so $N$ bitstrings give at most $2N$
  strings per spin and $\dsub \le (2N)^2$ (dashed); a molecule falls below this
  ideal bound where halves repeat, and flattens where it runs out of distinct
  bitstrings. \fefours{}, whose sampled halves almost never repeat, stays on
  the bound. Top right: synthetic excitation rank needed for each molecule and $\nalpha$; a row
  ends where the molecule's $\alpha$-string pool is used up. In the
  synthetic dataset $\dsub = \nalpha^2$ exactly. Bottom: number of the thirteen
  configurations that converged at each size, quantum-sampled and synthetic.}
  \label{fig:datasets}
\end{figure}

\Cref{fig:datasets} shows how the two datasets are built and how many solver configurations converged at each subspace size. In the quantum-sampled dataset a subspace ladder step is the number of
distinct bitstrings drawn, $N$. The ten organic molecules were each measured with \num{1500000}
samples~\autocite{schuhmacher2026sqddata}, the \halfmobius{} molecule with \num{1536000} and \fefours{} with \num{2000000}; raw samples are more than \SI{99.9}{\percent} distinct, except on the \halfmobius{} molecule
(\SI{92}{\percent}), and \numrange{1864}{110105} survive the particle-number
filter. Surviving samples are more than \SI{97}{\percent} distinct, except on the \halfmobius{} molecule
(\SI{70}{\percent}), so the figure shows distinct surviving bitstrings. A system with
fewer distinct bitstrings than a ladder step uses its whole set, so its dimension stops
growing there; six of the twelve molecules saturate before the top of the ladder. In the
synthetic dataset a subspace ladder step is the number of strings per spin, $\nalpha$, which is set directly as an input, by design;
the excitation rank it needs is the smallest $r$ whose $\alpha$ pool holds
$\nalpha$ distinct strings, and a molecule's ladder ends at $\nalpha = \num{18000}$, or where its whole pool of $\binom{\norb}{\nel}$ strings, is used up.

\section{Kernel and device of the hybrid backends}\label{app:kernel}

\begin{figure}[htbp]
  \centering
  \includegraphics[width=\textwidth]{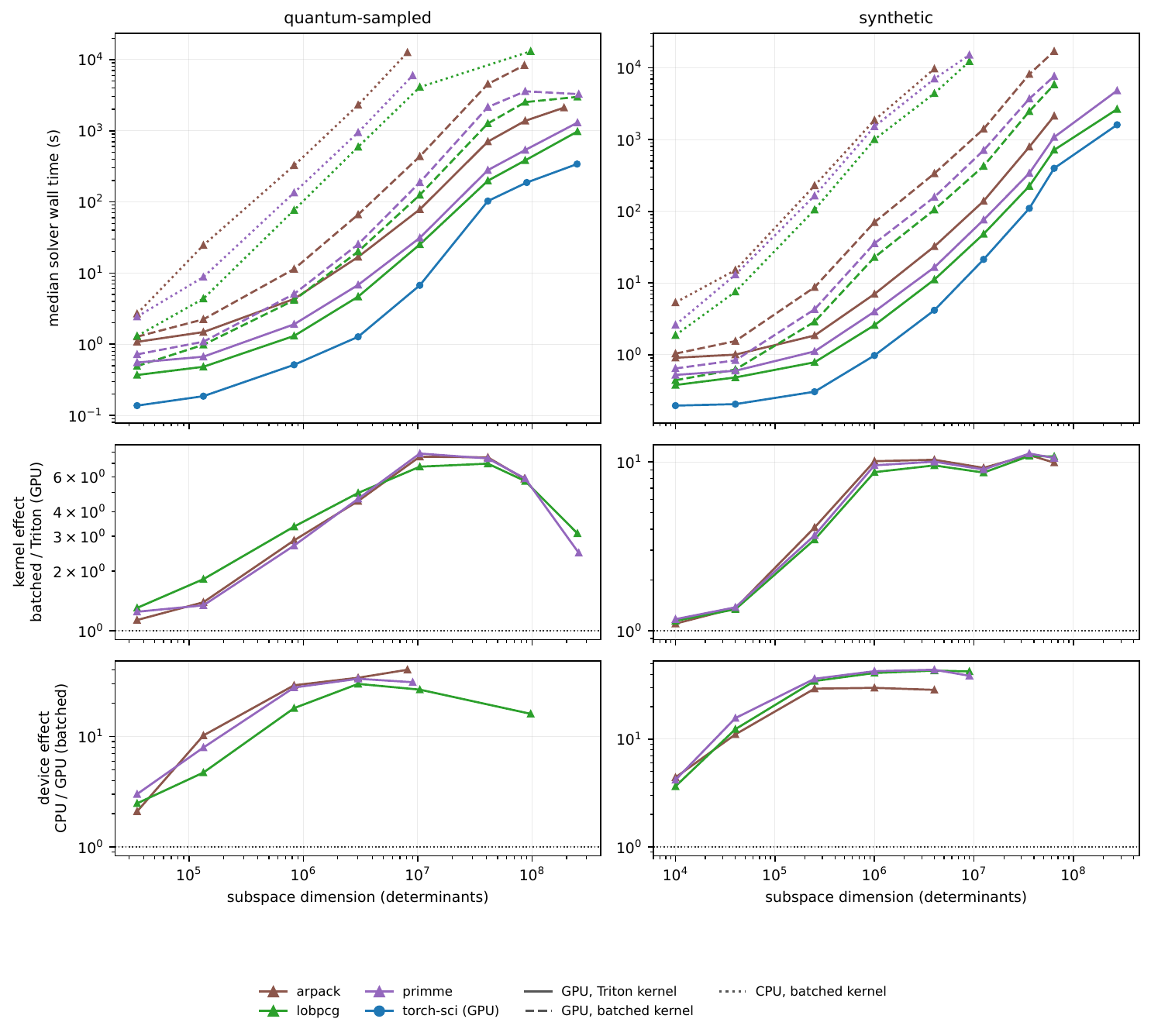}
  \caption{Hybrid backends by matvec kernel and device: on GPU with the Triton
  (solid) or the batched (dashed) kernel, and on CPU with the batched kernel (dotted);
  quantum-sampled (left) and synthetic (right) datasets. Top: median wall time over
  molecules against subspace dimension, \texttt{torch-sci} on GPU for reference.
  Middle: kernel effect, batched over Triton time on the GPU. Bottom: device effect, CPU
  over GPU time with the batched kernel. Ratios use subspaces both variants completed.
  Dimensions are binned and points pool at least three molecules, as in
  \cref{fig:time_agg}.}
  \label{fig:kernel}
\end{figure}

\Cref{fig:kernel} compares \texttt{arpack}, \texttt{lobpcg} and \texttt{primme} run
with the Triton matvec kernel that \texttt{torch-sci} uses on GPU, as in the main
text, and with the general batched PyTorch kernel that \texttt{torch-sci} also uses on CPU (and \textit{can} use on GPU instead of the more optimized Triton kernel), at otherwise identical settings. Energies
agree to \SI{2e-5}{\milli\hartree} and peak GPU memory to within \SI{4}{\percent}. The
Triton kernel makes each solve a median \numrange{3.3}{3.4} times faster on the
quantum-sampled data and \numrange{8.0}{8.2} times on the synthetic, rising to about
\num{7} and \num{10} times above $10^{7}$ determinants and up to \num{14} times at most.
With the batched kernel the hybrid solvers are \numrange{13}{17} times slower than
\texttt{torch-sci} on GPU; with the Triton kernel, \num{2.4} to \num{3.0} times.

The same three solvers were also run entirely on CPU, with the batched kernel, so the
GPU and CPU runs differ only in where the matvec runs. Moving the matvec to the GPU
makes each solve a median \numrange{16}{17} times faster on the quantum-sampled data and
\numrange{24}{37} times on the synthetic. On CPU these solvers are slower than every CPU
configuration in the main text and stop on wall time on nearly every molecule, so they
are reported only here.

\section{Integer overflows in the benchmarked builds}\label{app:limits}

Two backends stop at their largest subspaces for a reason that is neither memory nor
time: a count exceeds a 32-bit integer limit. Both limits are in upstream code that we
used as released, not in our interface, and both lie at the top of the range we
benchmarked, above $2\times10^{8}$ determinants. Every subspace below them runs
correctly. We
benchmarked the releases available today rather than patching them. The reach
figures label these stops ``integer overflow''.

\paragraph{\texttt{arpack}.} We call ARPACK through SciPy (version 1.18.1, from PyPI).
Its wheels build ARPACK with 32-bit integers (the LP64 interface), so no array it
handles can have more than $2^{31}-1$ elements. The Krylov basis holds
$N_{\mathrm{cv}} = 21$ vectors of the packed spin-sector length, about
$\nalpha(\nalpha+1)/2$, and reaches that bound above $\nalpha \approx \num{14300}$,
$\dsub \approx 2.1\times10^{8}$. Every \texttt{arpack} run above that size stops with a
segmentation fault at its first solve, with host memory well below its cap; every run
below it completes.

\paragraph{\texttt{sbd}.} We use the \texttt{sbd-eigensolver} Python bindings
(\texttt{Qiskit/sbd-eigensolver-python}, version 1.6.1, commit \texttt{f37c430}), which
vendor upstream \texttt{sbd}~\autocite{sbd2026} (\texttt{r-ccs-cms/sbd}) at commit \texttt{93ebabe}. In
that version, the GPU matvec computes the opposite-spin part of $\ham$ in a single
Thrust kernel launch over all pairs of single-excitation strings. When the number of
pairs reaches $2^{40}$, the launch needs more than $2^{31}-1$ thread blocks, the CUDA
limit, and fails without raising an error. The matvec then omits the opposite-spin
couplings, and the solver converges, by its own residual criterion, to the ground
state of that incomplete operator. This happens only at six synthetic subspaces, on
\texttt{mol\_176}, \texttt{mol\_375}, \texttt{mol\_672} and \texttt{mol\_675} at
$\dsub \ge 2.25\times10^{8}$, where the energies are
\SIrange{64}{127}{\milli\hartree} too high and the failure is therefore unmistakable.
No quantum-sampled subspace reaches the limit, and \texttt{sbd} on CPU is unaffected.
We exclude these six results and record the stop as an integer overflow. Upstream
\texttt{sbd} has since replaced the single launch with a chunked one (commit
\texttt{85ca749}, part of a performance update), and with it the same subspaces give the
correct energies, at about twice the wall time of the incomplete matvec. The released
bindings had not yet moved to that version when we ran the benchmark.

\section{\texttt{torch-sci} implementation}\label{app:torchsci}

\texttt{torch-sci} is open source, in the \texttt{packages/torch-sci-solver} directory of
the \texttt{sci-solvers} repository (\scisolversurl{}).

\subsection{Design rationale}

Subspace dimensions in \ac{sqd} workloads are large, typically $10^6$ to
$10^9$ determinants in this benchmark, so a dense Hamiltonian would hold up to
$10^{18}$ entries, and even a sparse one, with each determinant coupled to many
others by single and double excitations, would store far more non-zeros than the
wavefunction has amplitudes.
Fortunately, the sparsity is structured. 
Slater--Condon rules determine which determinants
couple, so the coupling pattern can be derived from index arithmetic rather than stored.

\texttt{torch-sci} therefore never assembles the Hamiltonian, not even sparsely.
Each matvec regenerates the excitation structure it needs from determinant-index
tables and applies the integrals directly. The cost is recomputation every
iteration; the benefit is that memory scales with the wavefunction and the
excitation tables rather than the number of non-zeros in the Hamiltonian.

\subsection{The matvec}

Over a \ac{tpb} subspace the wavefunction is indexed linearly as
$k = i_\alpha N_\beta + i_\beta$, and \cref{eq:hamiltonian} decomposes into three
disjoint tasks: $\alpha$-only, $\beta$-only, and mixed $\alpha\beta$ double
excitations. Each becomes one fully batched Slater--Condon evaluation followed by
a single indexed scatter-add into the output vector.

Computing all excitations of a task at once would need temporary memory for each excitation, mostly to hold the integral values it uses. For large subspaces this exceeds the device memory, so the excitations are processed in chunks with a default size of 2×10⁶. Each chunk's result is added to the output before the next is computed. The temporary memory is set by the chunk size, amounting to a few gigabytes for a representative 36-orbital system, and does not grow with the subspace.

A Triton kernel exists for the
\ac{tpb} single-excitation path and is used in the GPU runs of \texttt{torch-sci} throughout the benchmark.

\subsection{Davidson iteration}

The eigensolver is a Davidson iteration with restarts; it follows \texttt{sbd} algorithmically and is verified against it numerically. 
Two
aspects are worth reporting, because they are where a naive GPU port loses its
advantage:

\begin{itemize}
    \item The projected subspace matrix, at most the Davidson block size squared
($10\times10$ in this benchmark), is diagonalized \emph{on the device}. Moving it to
the host each inner iteration would be considerably
slower, introducing a hard CUDA synchronization point per iteration.
\item Host synchronizations in the inner loop are reduced to two: the
convergence test and the re-orthogonalization test. Both need a Python boolean for
branching, and both read a single scalar. Normalization guards clamp the norm
away from zero rather than adding a condition, and the running eigenvalue and
residual norm stay as zero-dimensional device tensors, materialized once on
return.
\end{itemize}

This is important beyond single-device performance. \texttt{torch-sci} supports multi-GPU parallelization of independent \ac{sqd} batches using a thread pool. Because the batches are independent and each solve needs few host synchronizations, the batches should scale well across GPUs; we do not benchmark this scaling here. A separate distributed-memory mode splits one subspace across GPUs (\cref{sec:torchsci_beyond}).

Convergence is residual-based by default. An optional energy-difference criterion additionally requires
$|\Delta E|$ below a threshold, matching PySCF's two-condition stopping rule; this
guards against a residual dipping below tolerance on a wrong or excited Ritz
vector while the eigenvalue is still drifting.

\subsection{Basis modes}

\texttt{torch-sci} implements both subspace modes described in \cref{sec:contract}.
\ac{tpb}, the default and the mode used throughout this benchmark, derives its coupling structure from index arithmetic.
\ac{gdb} takes parallel determinant lists and applies full-determinant
Slater--Condon rules through a separate pair engine; since it cannot obtain the coupling
pattern from index arithmetic, it re-derives which determinants interact under an
explicit memory budget, auto-sized from free GPU memory by default.
\ac{gdb} returns a flat amplitude vector rather than a two-dimensional one, and
has no Triton path.

\subsection{Beyond the benchmarked configuration}\label{sec:torchsci_beyond}

Five capabilities of \texttt{torch-sci} were not exercised in this benchmark:
\begin{itemize}
  \item \emph{Complex Hamiltonians.} Problems with \ac{soc}, \ac{ghf} references
    or $k$-point sampling need complex Hermitian integrals. These are supported
    when the solver is built with a complex number type.
  \item \emph{A spinless path.} When spin is not conserved there is no
    $\alpha/\beta$ split, and each determinant is a set of occupied
    spin-orbitals. This path is selected automatically when a single electron
    count is given, reuses the determinant-list machinery of \ac{gdb} mode, and
    works with complex integrals only; it rejects a spin target, there being no
    $\alpha/\beta$ split to project against.
  \item \emph{Multiple roots.} Excited states can be solved for alongside the
    ground state, in both \ac{tpb} and \ac{gdb} modes.
  \item \emph{Reduced density matrices.} 1- and 2-\acs{rdm}s are available in the TPB, GDB and spinless path modes.
  \item \emph{Distributed-memory solves across GPUs.} Besides spreading independent
    batches over GPUs (see the Davidson iteration above), \texttt{torch-sci} can
    partition a \emph{single} subspace across GPUs, so that one solve is no longer bounded
    by one device's memory. The state vector and the Davidson subspace are split into
    contiguous blocks of determinants, one per process and GPU; the Hamiltonian stays
    matrix-free, each process computes the matvec rows it owns, fetching from the
    other processes only the amplitude rows it references in \ac{tpb} mode, and the
    Davidson projections are formed with collective reductions, leaving only the small
    projected eigenproblem replicated. The mode covers \ac{tpb}, \ac{gdb} and the
    spinless path, real and complex integrals, multiple roots, the spin penalty and
    \acs{rdm}s. It runs over NCCL on GPUs or Gloo on CPUs, on one node or several
    (through a \texttt{torchrun} or Slurm launch), and can checkpoint the Davidson state
    for restart. The integrals are replicated on every GPU, so the mode enlarges the
    reachable subspace dimension rather than the active space.
\end{itemize}

\section{Replication on a second cluster}\label{app:second_cluster}

As a robustness check, we repeated part of the quantum-sampled benchmark on a second cluster, with
different host CPUs and a different job scheduler, for \fefours{} and the \halfmobius{} molecule only:
\texttt{torch-sci} on GPU, \texttt{lobpcg} and \texttt{arpack} in hybrid mode, and the same two on CPU
with the batched kernel. The protocol is the main paper's (standard subsample ladder, input files, seed
and \SI{6}{\hour} solve limit, three repeats after a warm-up). \Cref{tab:xc_setup} lists the differences in
hardware and resources; the CPU jobs had twice the cores.

\begin{table}[htbp]
  \centering
  \caption{Setup of the second-cluster runs against the main paper's. The job configurations are the
  resources given to one job of a GPU or hybrid configuration and of a CPU configuration; their
  memory is host RAM, separate from the GPU's own memory.}
  \label{tab:xc_setup}
  \small
  \begin{tabular}{lll}
\toprule
 & main paper & second cluster \\
\midrule
CPU & Intel Xeon (Cascade Lake) & AMD EPYC 7763 / AMD EPYC 7773X \\
GPU & NVIDIA A100-SXM4, \SI{80}{\giga\byte} GPU memory & NVIDIA A100-SXM4, \SI{80}{\giga\byte} GPU memory \\
GPU job config & 1 GPU, 8 cores, \SI{100}{\gibi\byte} host RAM & 1 GPU, 8 cores, \SI{100}{\gibi\byte} host RAM \\
CPU job config & 16 cores, \SI{200}{\gibi\byte} host RAM & 32 cores, \SI{200}{\gibi\byte} host RAM \\
time per solve & \SI{6}{\hour} & \SI{6}{\hour} \\
dataset & quantum-sampled, synthetic & quantum-sampled only \\
molecules & 12 & 2 (\fefours{}, \halfmobius{}) \\
repeats & 3 & 3 \\
\bottomrule
\end{tabular}

\end{table}

\subsection{Largest subspace reached}

\begin{figure}[htbp]
  \centering
  \includegraphics[width=\textwidth]{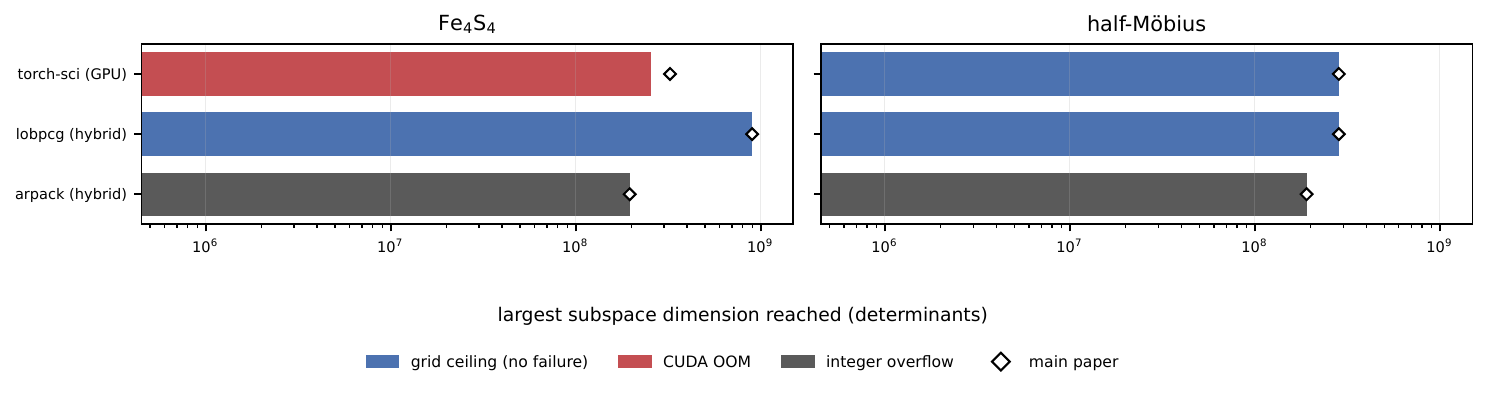}
  \caption{Largest subspace solved per configuration on the quantum-sampled data, colored by why the next size was not
  reached, as in \cref{fig:reach}. Diamonds: the main paper's largest converged subspace for the same
  configuration.}
  \label{fig:xc_reach}
\end{figure}

\Cref{fig:xc_reach} compares the largest subspace solved with the main paper's for the GPU and
hybrid configurations. \xcReachMatch{} of \xcReachTotal{} bars end where the main paper's do, for the
same reason. The sixth, \texttt{torch-sci} on \fefours{}, passes \xcTorchFeOurs{} determinants and runs
out of GPU memory at the next size of the ladder, \xcTorchFeNext{}. The main paper's runs of this configuration
used a finer ladder near the top and also passed a subspace of \xcTorchFePaper{} determinants. The inputs are the same.

\subsection{Wall time and host memory}

\begin{figure}[htbp]
  \centering
  \includegraphics[width=\textwidth]{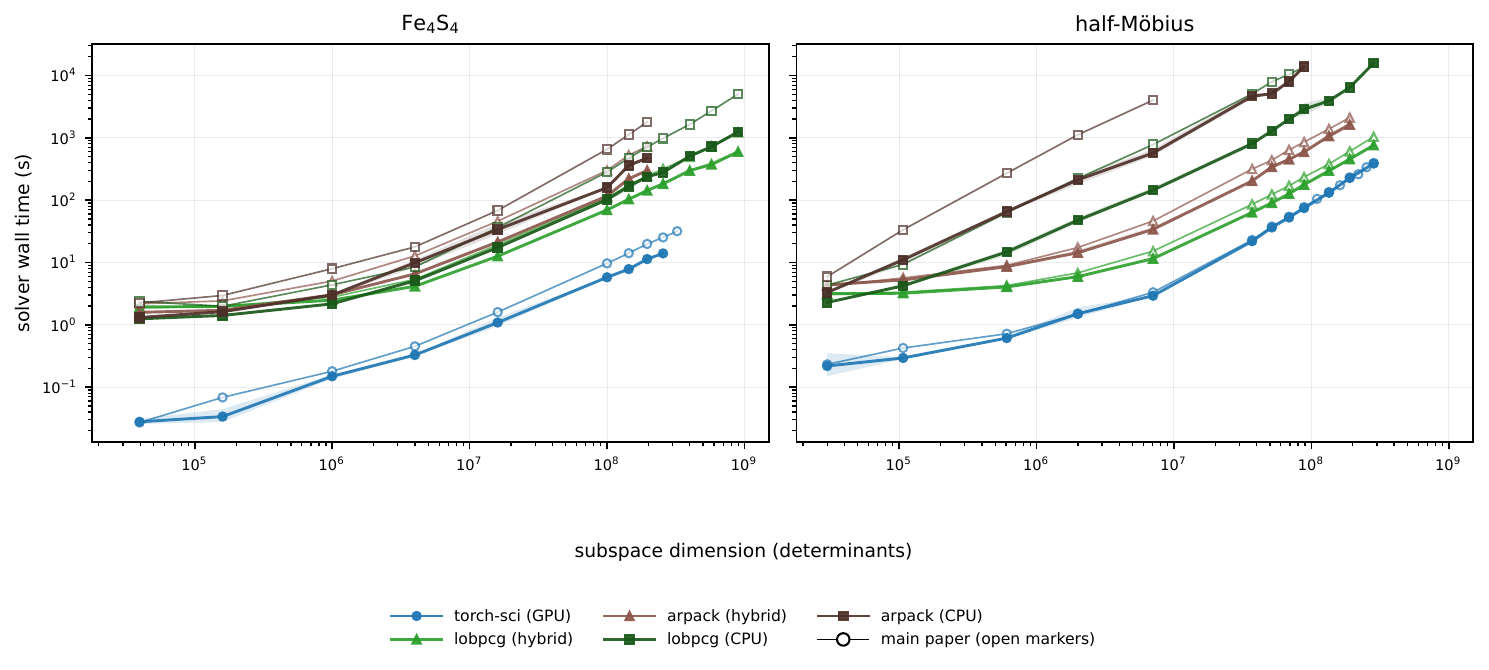}
  \caption{Solver wall time against subspace dimension on the quantum-sampled data for \fefours{} (left) and \halfmobius{}
  (right), with common axis limits and conventions as in \cref{fig:time_vs_dim}; CPU configurations
  (batched kernel) are in a darker shade of the solver's color. Points are means of three repeats
  within one job and bands their min--max, which understates the variation between jobs. Open
  markers, thinner lines: the main paper.}
  \label{fig:xc_time}
\end{figure}

\begin{figure}[htbp]
  \centering
  \includegraphics[width=\textwidth]{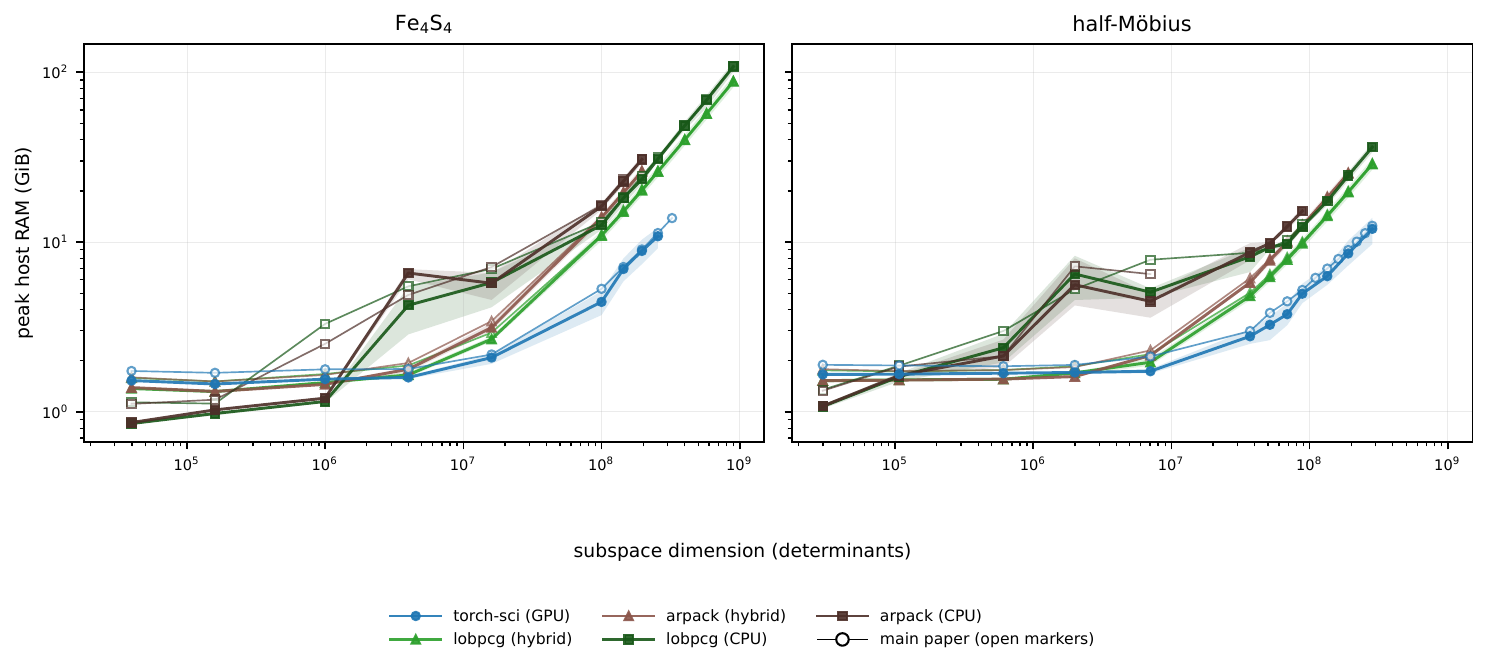}
  \caption{Peak host RAM against subspace dimension on the quantum-sampled data, mean of three repeats within one job with their
  min--max as a band. Conventions as in \cref{fig:xc_time}.}
  \label{fig:xc_memory_host}
\end{figure}

\Cref{fig:xc_time,fig:xc_memory_host} show the per-molecule results with the main paper's alongside,
compared at the \xcVsCells{} subspaces both solved. \texttt{torch-sci} on GPU is the fastest wherever it
and another configuration were solved, by a median of \xcLeadFe{} times on \fefours{} and \xcLeadMoe{}
times on the \halfmobius{} molecule, and energies agree with the main paper's to within
\xcVsDeMilli{}. GPU and hybrid jobs, whose resources were identical, take a median \xcVsGpuPool{} times
the main paper's time, and CPU jobs, which had twice the cores, \xcVsCpuPool{} times: \xcCoreFactor{} of
the GPU value, about what twice the cores gives. Peak host RAM is \xcVsRam{} times the main paper's.

The bands in the figures are the min--max of the three repeats within one job, a median spread of
\xcBandT{} of the mean in time. Between jobs the variation is larger: \xcPairs{} cells that we ran twice,
as separate jobs on different nodes, differ in time by a median factor of \xcRatioMedian{}
(\xcRatioLong{} for the \xcPairsLong{} of them where both solves took at least a second). Differences between the clusters of
this order, such as the GPU and hybrid ratio above, are therefore not meaningful, whereas the CPU
ratio is well beyond it. Overall, the second cluster behaves as expected: the same configurations lead,
the largest subspaces on GPU agree, and the times shift by amounts in line with the hardware and
resources.

\end{appendices}

\end{document}